\documentclass[11pt,english]{article}
\usepackage{lmodern}
\usepackage[T1]{fontenc}
\usepackage{soul}
\usepackage[latin9]{inputenc}
\usepackage{xcolor}
\usepackage{comment}
\usepackage{amsmath}
\usepackage{amssymb}
\usepackage{cancel}
\usepackage{stackrel}
\usepackage{graphicx}
\usepackage{setspace}
\usepackage{wasysym}
\usepackage{colortbl}
\usepackage{multirow}
\usepackage{physics}
\usepackage{bm}
\usepackage{upgreek}
\usepackage{jheppub}
\usepackage{babel}

\usepackage{geometry}
\usepackage{booktabs}
\hypersetup{
linkcolor=ForestGreen,
urlcolor=ForestGreen,
citecolor=ForestGreen,
linktocpage=true
}
\usepackage[capitalise, english]{cleveref}

\definecolor{darkred}{rgb}{0.6,0,0}
\definecolor{darkpurple}{rgb}{0.5,0,0.5}
\definecolor{ForestGreen}{RGB}{34,139,34}

\newcommand{\GeV}{\,\mathrm{GeV}}
\newcommand{\TeV}{\,\mathrm{TeV}}

\title{\boldmath Dark Matter from flavour deconstruction}

\author[1]{Mario Fern\'andez Navarro,}
\author[1]{Gino Isidori,}
\author[2]{Adri\'an Moreno--S\'anchez,}
\author[3, 4]{and Arianna Tinari}
\affiliation[1]{Physik-Institut, Universit\" at Z\" urich, CH 8057 Z\" urich, Switzerland}
\affiliation[2]{Departamento de F\'isica Te\'orica y del Cosmos, Universidad de Granada, Campus de Fuentenueva, E-18071 Granada, Spain}
\affiliation[3]{Theory Group, Lawrence Berkeley National Laboratory, Berkeley, CA 94720, USA}
\affiliation[4]{Leinweber Institute for Theoretical Physics, University of California, Berkeley, CA 94720, USA}

\emailAdd{mario.fernandeznavarro@physik.uzh.ch}
\emailAdd{gino.isidori@physik.uzh.ch}
\emailAdd{adri@ugr.es}
\emailAdd{atinari@lbl.gov}

\abstract{
We investigate dark-matter stability as a consequence of flavour deconstruction in a minimal model featuring flavour-deconstructed hypercharge. The dark-matter candidate is a vector-like fermion with 
opposite charges under the flavour-dependent $U(1)$ groups,
whose stabilisation is ensured by the residual discrete gauge symmetry preserved by the same scalar fields responsible for the Yukawa hierarchies. The resulting framework is highly predictive. After imposing electroweak and collider bounds, as well as direct-detection limits, the correct relic abundance requires a dark-matter mass in a well-defined window between 2 and 16~TeV. This, in turn, confines the scale of flavour deconstruction to the multi-TeV regime, making its dynamics experimentally testable.
In the limit of negligible Majorana masses, a large fraction of the allowed parameter region can be tested by the next phase of 
large-scale noble-gas direct-detection experiments. The same field content permits small Majorana masses: in such a case the possibility to test the model via direct-detection experiments gets weakened, but the model could be completely probed by the $Z$-pole run at FCC-ee together with light dilepton searches at FCC-hh.}

\begin{document}
\makeatletter
\gdef\@fpheader{}
\makeatother

\maketitle \flushbottom

\pagenumbering{arabic}
\setcounter{page}{1}
\allowdisplaybreaks

\newpage

\section{Introduction}
Flavour deconstruction (FD) provides a framework for explaining the hierarchical flavour structure of the Standard Model (SM) as a consequence of gauge symmetry. The SM gauge group is extended in the ultraviolet to a product of generation-dependent factors, whose sequential breaking recovers flavour universality at low energies. With the Higgs field charged only under the gauge symmetry acting on the third generation, this breaking naturally yields hierarchical Yukawa couplings~\cite{Bordone:2017bld,Allwicher:2020esa,Davighi:2023iks}.

Several explicit realisations of this general framework have been proposed and analysed recently~\cite{Greljo:2018tuh,
FernandezNavarro:2023rhv,Davighi:2023evx,FernandezNavarro:2024hnv, 
Barbieri:2023qpf, FernandezNavarro:2023hrf,Davighi:2023xqn,Fuentes-Martin:2020bnh,Fuentes-Martin:2022xnb,Covone:2024elw,Davighi:2025cqx,FernandezNavarro:2025zmb,Lizana:2024jby,Fuentes-Martin:2024fpx}. Beyond generating mass hierarchies, FD yields approximate flavour symmetries that suppress flavour-changing neutral currents. The dynamics distinguishing the third generation from the lighter families can consequently lie around the TeV scale, while satisfying flavour and collider constraints. This makes FD an attractive starting point for addressing the electroweak hierarchy problem with new TeV-scale physics coupled predominantly to the third generation~\cite{Fuentes-Martin:2020bnh,Fuentes-Martin:2022xnb,Covone:2024elw,Davighi:2025cqx,Lizana:2024jby}.

Our goal in this paper is to investigate whether the same flavour-breaking sector can also account for dark-matter (DM) stability. Dark matter coupled through non-universal gauge interactions has been studied in Refs.~\cite{Bishara:2015mha,Calibbi:2015sfa,Falkowski:2018dsl,Guadagnoli:2020tlx,Baker:2021llj,Demetriou:2025ewa,Biondini:2026ryb,Blennow:2026psy,Landini:2026fwq}. However, among the works which considered FD, the link between DM stability and FD, if any, was not manifest. Our aim is to realise the DM stabilising symmetry directly as a remnant of the underlying FD gauge symmetry. Such a symmetry would ensure DM stability \textit{at all orders} in the effective theory, in contrast to scenarios where DM is only accidentally stable at the level of the renormalisable Lagrangian.

We realise this idea within a minimal FD framework in which only hypercharge is generation dependent, 
$U(1)_{Y_{12}}\times U(1)_{Y_3}$, namely SM hypercharge is the flavour-independent generator $Y=Y_{12}+Y_3$~\cite{FernandezNavarro:2023rhv,Davighi:2023evx,FernandezNavarro:2024hnv}. We find the abelian gauge structure to be particularly well suited to our purpose: a fermion can carry opposite charges under the two $U(1)$ factors, remaining neutral under SM hypercharge while coupling to the TeV-scale $Z'$ gauge boson that interacts with SM fermions, leading to a predictive gauge portal. By choosing these charges appropriately relative to those of the flavour-breaking scalars, their vacuum can preserve a residual discrete gauge symmetry under which the new fermion is odd and all SM fields are even. We thus obtain a stable DM candidate by introducing a single SM-singlet vector-like fermion, without requiring additional scalar fields or imposing a new stabilising symmetry~\cite{KraussWilczek1989,Petersen:2009ip,Batell:2010bp}.

The gauge matching to SM hypercharge implies further restrictions on the model, providing a lower bound on the DM couplings to SM fields which forbids decoupling through arbitrarily weak couplings compensated by tuning the annihilation resonance. Complementary, the relic-density requirement prevents the DM and $Z'$ masses to be much larger than the TeV scale, avoiding a decoupling behaviour otherwise present in the flavour theory. The resulting framework combines minimality with predictivity and experimental testability. In the Dirac limit, its gauge phenomenology is controlled by just three parameters, \((m_\psi,M_{Z'},g_3)\), which jointly determine the DM annihilation cross-section and relic abundance, the nuclear scattering rate relevant for direct detection, together with the electroweak and collider signatures.

The same field content also permits Majorana masses for the dark fermion. We therefore consider an extension allowing both Dirac and Majorana mass terms, focusing on the pseudo-Dirac limit where the induced mass splitting is small. Such a splitting, which represents the fourth relevant parameter of the model, can weaken direct-detection bounds while leaving thermal coannihilation and electroweak and collider constraints essentially unchanged. In the elastic limit, the model satisfies all experimental bounds and reproduces the observed relic abundance within a well-defined DM mass window of a few TeV to about 16 TeV, and all parameter space can be tested with future direct-detection analysis, while the Majorana scenario can be fully tested through the FCC program. For splittings of \(\mathcal O(100\,{\rm keV})\), the DM mass can be as low as \(2\,{\rm TeV}\), although the model does not provide a good fit to the event recently observed by LZ~\cite{LZ:2026axp}, if interpreted as inelastic DM scattering, due to the complementary electroweak and LHC constraints.

The paper is organised as follows. Section~\ref{sec:model} introduces the model, its stabilising symmetry, and the Dirac and Majorana limits. Section~\ref{sec:relic} discusses thermal freeze-out and the treatment of resonant annihilation, while Sec.~\ref{sec:dd} describes elastic and inelastic nuclear scattering. In Sec.~\ref{sec:results}, we combine the constraints, present the framework for the cross-section--mass prediction, and examine the high-recoil LZ event. We conclude in Sec.~\ref{sec:conclusions}.

\section{The model}\label{sec:model}
\subsection{Field content and DM stability}
The gauge group above the flavour-breaking scale is \cite{FernandezNavarro:2023rhv,Davighi:2023evx}
\begin{equation}
 SU(3)_c\times SU(2)_L\times U(1)_{Y_{12}} \times  U(1)_{Y_3}\,,
\end{equation}
where $Y_3$ ($Y_{12}$) acts as the SM hypercharge on the third family (the first two families).
The symmetry breaking $U(1)_{Y_{12}} \times  U(1)_{Y_3}\to U(1)_{Y}$,
which implies a massive $Z'$ boson associated to the combination of broken generators, occurs via two link fields
$\phi_\ell$ and $\phi_q$, whose $U(1)$ charges  are given in Table~\ref{tab:model}. 
Charging the electroweak Higgs doublet only under $U(1)_{Y_3}$ implies that only third-family Yukawa couplings are renormalisable, while those involving light fields 
require higher-dimensional operators with appropriate insertions of $\phi_{\ell,q}$~\cite{FernandezNavarro:2023rhv,Davighi:2023evx,FernandezNavarro:2024hnv},
\begin{equation}
Y_{u,d}\sim
\begin{pmatrix}
c_{ij}^{u,d}\epsilon_\ell & c_{i3}^{u,d}\epsilon_q \\
c_{3j}^{u,d}\epsilon_\ell\epsilon_q & y_3^{u,d}
\end{pmatrix},
\qquad
Y_e\sim
\begin{pmatrix}
c_{ij}^{e}\epsilon_\ell & c_{i3}^{e}\epsilon_\ell \\
c_{3j}^{e}\epsilon_\ell^2 & y_3^e
\end{pmatrix}\,,
\end{equation}
where $\epsilon_{\ell,q}=\langle \phi_{\ell,q}\rangle/\Lambda$ and $i,j=1,2$.
The assumption $\epsilon_{\ell,q} \ll 1$  then provides a natural justification  for the 
Yukawa hierarchies between third and light families.
A further deconstruction $U(1)_{Y_{1}}\times U(1)_{Y_2}\to U(1)_{Y_{12}}$ at higher energies can explain the remaining light family hierarchies \cite{FernandezNavarro:2023rhv,FernandezNavarro:2024hnv}; however, flavour-physics constraints implies the corresponding dynamics is necessarily decoupled from the TeV-scale dark matter phenomenology that we discuss here.

\begin{table}[t]
\centering
\begin{tabular}{l||c|c|c}
Field & $Y_{12}$ & $Y_3$ & Residual parity\\ \hline
$f_{1,2}$ & $Y_f$ & $0$ & $+$\\
$f_3$ & $0$ & $Y_f$ & $+$\\
$H$ & $0$ & $1/2$ & $+$\\
$\phi_\ell$ & $-1/2$ & $1/2$ & $+$\\
$\phi_q$ & $-1/6$ & $1/6$ & $+$\\
$\psi_L,\psi_R$ & $-1/4$ & $1/4$ & $-$\\
\end{tabular}
\caption{Field content in the usual hypercharge normalisation. For $f=(q,\ell,u,d,e)$, the charges $Y_f$ are respectively $1/6$, $-1/2$, $2/3$, $-1/3$, and $-1$. The dark fermion and link scalars are singlets under $SU(3)_c\times SU(2)_L$.}\label{tab:model}
\end{table}

Our key finding is that the same symmetry breaking responsible for generating the Yukawa hierarchies can also provide a mechanism for dark matter stability, with the abelian\footnote{Non-abelian gauge symmetries can also deliver residual parities, however we find this very constraining for the scalar sector of FD. For example, retaining a discrete $\mathbb{Z}_2$ from the center of $SU(2)$ requires to avoid bi-fundamentals, which are an essential ingredient for $SU(2)_L$ FD \cite{Davighi:2023xqn}. This motivated us to consider abelian deconstruction for a minimal DM model.} gauge structure particularly well suited to its realisation. To this end, we introduce a vector-like fermion $\psi$, singlet under $SU(3)_c \times SU(2)_L$, with opposite charges under the two hypercharge factors $\psi\sim(-X,X)$ like the link scalars. This ensures neutrality under SM hypercharge, hence avoiding an electric charge and an unsuppressed coupling to the $Z$ boson, while enforcing a coupling to the $Z'$ gauge boson associated to the deconstruction mechanism. An appropriate choice of the charge value $X$ then leaves $\psi$ odd under a residual \textit{gauge} parity that makes $\psi$ stable \textit{at all orders} in the effective theory.

The mechanism generalises the known idea that a $U(1)$ gauge symmetry spontaneously broken by a scalar with integer charge $q_\phi$ leaves an unbroken discrete subgroup $\mathbb{Z}_{\phi}$ associated to the elements
$\alpha = 2\pi n / q_\phi$, yielding transformations that leave invariant the vacuum, $\langle\phi\rangle\rightarrow e^{i\alpha q_\phi}\langle\phi\rangle = e^{i2\pi n}\langle\phi\rangle$, 
but can act non-trivially on matter \cite{KraussWilczek1989,Petersen:2009ip,Batell:2010bp}. Here we show that our deconstruction theory can achieve a similar mechanism. Multiplying the charges of Table~\ref{tab:model} by 12 to work in integer normalization\footnote{Note that by multiplying the charges of the links scalars by $6N$ one achieves different integer normalizations, under which the vacuum-invariance condition is $\alpha_3-\alpha_{12}=2\pi n/N$, leading to a residual symmetry $\mathbb{Z}_N$ under which all SM fields are neutral. Our minimal choice $N=2$ delivers the minimal parity required to make $\psi$ stable.} gives link charges $(-6,6)$ and $(-2,2)$, which transform the vacuum as $\langle\phi_\ell\rangle\rightarrow e^{-i6(\alpha_3-\alpha_{12})}\langle\phi_\ell\rangle$ and $\langle\phi_q\rangle\rightarrow e^{-i2(\alpha_3-\alpha_{12})}\langle\phi_q\rangle$. Imposing invariance of the vacuum then provides the two equations
\begin{equation}
2(\alpha_{3}-\alpha_{12})=2\pi n_{1}\,,\qquad 6(\alpha_{3}-\alpha_{12})=2\pi n_{2}\,,\label{eq:Z2_eqs}
\end{equation}
where $n_1$ and $n_2$ are integer numbers. These equations are equivalent to $\alpha_3-\alpha_{12}=\pi n$ with $n=n_1=n_2/3$. Modulo $2\pi$, there are two distinct solutions: $\alpha_3=\alpha_{12}$, which corresponds to the diagonal $U(1)_Y$, and $\alpha_3=\alpha_{12}+\pi$, which corresponds to a disconnected component originated by the discrete element $(0,\pi)$, which acts as $P=e^{iY_3\pi}$ in integer normalization. Returning to the normalization of Table~\ref{tab:model}, the full symmetry breaking pattern then leaves a residual discrete parity
\begin{equation}
 U(1)_{Y_{12}}\times U(1)_{Y_3}\longrightarrow U(1)_Y\times\mathbb Z_2,
 \qquad P=(-1)^{12\times Y_3}\,.
\end{equation}
It follows immediately from Table~\ref{tab:model} that all SM fields and both link scalars are even under this transformation. In particular, the electroweak Higgs is even, so the residual discrete symmetry is also preserved by electroweak symmetry breaking. The lightest odd state is consequently stable, including against higher-dimensional operators respecting the gauge symmetry, since the $\mathbb Z_2$ is a residual gauge parity, rather than an accidental symmetry of the renormalisable Lagrangian. In order for $\psi$ to be odd, the charge factor $X$ must be an odd multiple of $1/12$, e.g.~$X=1/12,\, 3/12,\, 5/12\,...$. Here we choose the particularly simple option $X=1/4$ which, as we shall see next, allows renormalisable Majorana masses.

\subsection{Dirac and Majorana limits}\label{sec:spectrum}
 The field content in Table~\ref{tab:model} additionally allows renormalisable Yukawa interactions that generate Majorana mass terms for the two chiral components of the DM field once $\phi_\ell$ acquires a vacuum expectation value.
 In this case, it is more transparent to adopt a notation in terms of Weyl fermions: defining $\eta=\psi_L$ and $\xi=\psi_R^c$, we can write
\begin{equation}
 -\mathcal L_{\rm mass}=m_D\eta\xi+
 \frac12 y_L\phi_\ell^\dagger\eta\eta+
 \frac12 y_R\phi_\ell\xi\xi+\mathrm{h.c.}
\end{equation}
For $\langle\phi_\ell\rangle\not=0$, the symmetric mass matrix assumes the form
\begin{equation}\label{eq:mass}
 \mathcal M=\begin{pmatrix}m_L&m_D\\m_D&m_R\end{pmatrix}\,,
 \qquad m_{L,R}=y_{L,R}\langle\phi_\ell\rangle\,,
 \qquad U^T\mathcal M U=\operatorname{diag}(m_1,m_2)\,.
\end{equation}
In general, the two mass eigenstates are the 
Majorana fields $\chi_1$ and $\chi_2$
which combine into a single Dirac field $\psi$ in the limit $y_{L,R}\to 0$. Note that small Majorana masses are technically natural because in the limit where they vanish the $U(1)_\psi$ dark-fermion number is conserved. Alternatively, having chosen $X=1/12$ would allow similar Majorana masses with $\phi_q$ instead of $\phi_\ell$, while larger charges would allow them at non-renormalisable level, e.g. $X=5/12$ would allow the dimension six operator $\eta\eta (\phi^\dagger_\ell)^2\phi_q$. This could motivate their smallness from the same EFT expansion that explains fermion mass hierarchies. Taking the charge $X$ much larger would then make Majorana masses too small for the relevant energy of nucleon recoils, and constrain the perturbativity of the model. Instead, our particular choice $X=1/4$ is interesting phenomenologically because allows to interpolate continuously between the Dirac, pseudo-Dirac and heavier Majorana regimes.

In particular, for $m_D>0$ and $|m_{L,R}|\ll m_D$, the spectrum is pseudo-Dirac:
\begin{equation}
 m_{1,2}\approx m_D\mp\frac{|m^*_L+m_R|}{2},
 \qquad \delta\equiv m_2-m_1\approx |m^*_L+m_R|.
\end{equation}
For the phenomenology, we focus mostly on this limit and on the Dirac limit, denoting by $m_\psi\approx m_D$ the common mass of the nearly degenerate pair.

\subsection{Interactions between DM and SM fields}\label{sec:couplings}
The massive $Z'$ gauge boson resulting from the  symmetry breaking $U(1)_{Y_{12}}\times U(1)_{Y_{3}}\to U(1)_{Y}$, with mass
\begin{equation}
 M_{Z'}^2 = (g_{12}^2+g_3^2)  \left(\frac{v_\ell^2}{4}+\frac{v_q^2}{36}\right)\,,
  \end{equation}
where $v_{\ell,q}\equiv\sqrt{2}\langle\phi_{\ell,q}\rangle$, is the mediator field connecting the DM sector to the SM one. The relevant interactions of the $Z'$ are described by 
\begin{equation}
 \mathcal{L}_{Z'}^{\rm int} \supset Z'_\mu \Big( g_\psi\bar\psi\gamma^\mu\psi+\sum_f g_f\bar f\gamma^\mu f+g_H H^\dagger 
 i\overleftrightarrow D^\mu H\Big)\,.
 \label{eq:LZprime}
\end{equation}Importantly, the two gauge couplings $g_3$ and $g_{12}$ are constrained by the matching condition 
 \begin{align}
 g_Y&=\frac{g_{12}g_3}{\sqrt{g_{12}^2+g_3^2} }\,, 
 \label{eq:matching}
\end{align}
which allows us to eliminate $g_{12}$ in terms of $g_3$ and $g_Y$. Doing so, the values of the couplings in 
(\ref{eq:LZprime}) are 
\begin{equation}
 g_\psi =\frac{g_3^2}{4\sqrt{g_3^2-g_Y^2}}\,, \qquad 
  g_H=\frac12\sqrt{g_3^2-g_Y^2}\,, \qquad 
\end{equation}
and for each chiral SM fermion
\begin{equation}
 g_f=-Y_{12}^f\frac{g_Y^2}{\sqrt{g_3^2-g_Y^2}}
       +Y_3^f\sqrt{g_3^2-g_Y^2}\,.
 \end{equation}
 For later purposes, we also introduce a four-component Dirac notation where 
the $Z'$ fermionic current assumes the form $\bar f\gamma^\mu(g_V^f+g_A^f\gamma^5)f$, with 
 $g_V^f=(g_{f_R}+g_{f_L})/2$ and $g_A^f=(g_{f_R}-g_{f_L})/2$.

In the presence of non-vanishing Majorana masses,
we can express the fermion currents in terms of mass eigenstates using $(\eta,\xi)^T=U(\chi_1,\chi_2)^T$. This implies 
\begin{equation}\label{eq:majoranacurrent}
 \mathcal L\supset g_\psi Z'_\mu\,
 \chi_i^\dagger\bar\sigma^\mu
\left[U^\dagger\begin{pmatrix}1&0\\0&-1\end{pmatrix}U\right]_{ij} \chi_j.
\end{equation}
In the pseudo-Dirac limit the leading term is the off-diagonal vector interaction $g_\psi Z'_\mu\bar\chi_1\gamma^\mu\chi_2$, while the diagonal axial couplings are suppressed by $\delta/m_\psi \ll 1$ .

Crutially, the matching condition (\ref{eq:matching}) implies $g_{12},g_3>g_Y$ and
\begin{equation}\label{eq:floor}
 g_\psi\geq\frac{g_Y}{2},
\end{equation}
with the equality holding for $g_{12}=g_3=\sqrt2g_Y$. Therefore, the gauge couplings themselves cannot be made small due to the matching with hypercharge, and consequently the dark fermion coupling cannot be made smaller than $g_Y/2$. For $g_3\gg g_Y$, the mediator couples preferentially to the third family and to the SM Higgs. Conversely, approaching $g_3=g_Y$ suppresses the third-family and Higgs couplings, while driving the light-family coupling large instead of decoupling the mediator from the phenomenology. Note that the Higgs coupling is a direct consequence of the Higgs being charged under the third family gauge factor, which is intrinsic to the explanation of Yukawa hierarchies, and will have an important impact for the prospects of direct detection. These considerations are fundamental to understand the predictivity of the model: {\em decoupling}  occurs only in the limit of   large $M_{Z'}$; however, a too large $M_{Z'}$ prevents to achieve the  observed relic density.

\section{Thermal abundance}\label{sec:relic}

\subsection{Relic density}

We assume a radiation-dominated thermal history and a reheating temperature sufficiently high for the dark fermion to reach thermal equilibrium with the SM bath. This assumption is well justified in our model, since for temperatures of order \(m_\psi\) the interaction rate mediated by the \(Z'\) is much larger than the Hubble expansion rate for the masses and gauge couplings of interest. Assuming a symmetric dark population and kinetic equilibrium during freeze-out, in the Dirac limit the total yield $Y=(n_\psi+n_{\bar\psi})/s_{\rm ent}$ obeys
\begin{equation}\label{eq:boltzmann}
 \frac{dY}{dx}=-\frac{s_{\rm ent}}{2Hx}
 \langle \sigma_{\psi\bar\psi}v\rangle (Y^2-Y_{\rm eq}^2),
 \qquad x=m_\psi/T,
\end{equation}
where $s_{\rm ent}$ is the entropy density and $H$ the Hubble rate. This expression assumes approximately constant entropy degrees of freedom, their temperature dependence can be included through the usual correction. The factor $1/2$ follows from counting particles and antiparticles together.

We denote by $T_f$ the freeze-out temperature, at which the
dark fermion departs from chemical equilibrium, and define
$x_f=m_\psi/T_f$. After freeze-out, the equilibrium yield
becomes exponentially suppressed compared to the actual
yield, $Y_{\rm eq}\ll Y$. Neglecting the equilibrium contribution, the integration of the Boltzmann equation yields
\begin{equation}
Y(\infty)=\left(
    \frac{1}{Y(x_f)}
    +\int_{x_f}^{\infty}dx\,
    \frac{s_{\rm ent}}{2Hx}
    \langle\sigma_{\psi\bar\psi} v\rangle(x)
    \right)^{-1}.\label{eq:Yield}
\end{equation}
The relic density is then obtained from $\Omega_\psi h^2=m_\psi s_{\rm ent}(\infty)Y(\infty)/(\rho_c/h^2)$, with $s_{\rm ent}(\infty)$ denoting the present-day entropy density. We require $\Omega_\psi h^2\simeq0.12$ \cite{Planck:2018vyg}, so that the dark fermion accounts for the full observed abundance.

In our numerical analysis we assume constant relativistic
degrees of freedom, neglect the first term in the parenthesis of Eq. \eqref{eq:Yield},
and crucially fix $x_f=28$, motivated by the typical values
$x_f\simeq25$--$30$ obtained with \texttt{micrOMEGAs}
in the parameter space of interest. This leads to a semi-analytical approach to the relic density calculation that allows faster parameter scans without losing much accuracy. 
As shown in Appendix \ref{app:relic_density}, comparison with \texttt{micrOMEGAs} shows that this semi-analytical treatment reproduces the relic density with a typical accuracy better than $5\%$, with our relic density contours in $(M_{Z'},g_3)$ displaced by less than $2.5\%$ in $95\%$ of the points.

Annihilation proceeds predominantly through $s$-channel
$Z'$ exchange into SM fermions,
$\psi\bar\psi\to Z'^{(*)}\to f\bar f$, particularly those
of the third family for $g_3\gg g_Y$ or the light families
for $g_3\to g_Y$. The $Zh$ and $W^+W^-$ final states typically provide corrections at the few-percent level, while annihilation into $Z'Z'$ is kinematically forbidden in most of the parameter space of interest. We include these channels for completeness, while channels involving the physical link scalars are assumed kinematically forbidden or sufficiently suppressed to be neglected. The thermally averaged annihilation rate is \cite{Gondolo:1990dk}
\begin{equation}
\langle\sigma_{\psi\bar\psi} v\rangle(x)=
\frac{x}{8m_\psi^5 K_2^2(x)}
\int_{4m_\psi^2}^{\infty} ds\,
\sigma_{\rm tot}(s)(s-4m_\psi^2)\sqrt{s}\,
K_1\left(\frac{x\sqrt{s}}{m_\psi}\right),\label{eq:thermal}
\end{equation}
where $K_1$ and $K_2$ are modified Bessel functions and
$\sigma_{\rm tot}$ includes the aforementioned channels when open.

The resonance region $M_{Z'}\simeq 2m_\psi$ is part of
our parameter space, and the enhancement of the
annihilation cross section remains relevant even away
from close alignment of the two masses.
Neither a contact-interaction nor a threshold-only
approximation adequately describes the annihilation rate
in this region. We therefore retain the full energy
dependence of the $Z'$ propagator, including the
absorptive part of the one-loop self-energy,
\begin{equation}\label{eq:propagator}
D(s)=s-M_{Z'}^2+i\sqrt{s}\,\Gamma_{Z'}(s),
\end{equation}
with thresholds included in the running width.
For the same reason, we retain the temperature dependence
of the thermally averaged annihilation rate throughout
the post-freeze-out evolution, rather than evaluating it
only at $x_f$. The expressions for the annihilation cross sections and partial decay widths, further details of the
semi-analytical calculation, and the aforementioned validation against \texttt{micrOMEGAs} are presented in Appendix~\ref{app:relic_density}.

In the pseudo-Dirac regime, both Majorana states are populated during freeze-out provided $\delta\ll T_f$. If interconversion maintains their relative chemical equilibrium, their total yield is governed by the effective coannihilation rate~\cite{Griest:1991kn}
\begin{equation}\label{eq:coann}
 \langle\sigma_{\rm eff}v\rangle=\sum_{i,j=1,2}r_i r_j\langle\sigma_{ij}v\rangle,
 \qquad r_i=\frac{n_i^{\rm eq}}{n_1^{\rm eq}+n_2^{\rm eq}}.
\end{equation}
The Boltzmann equation for this total yield has the coefficient $s_{\rm ent}\langle\sigma_{\rm eff}v\rangle/(Hx)$. In the degenerate limit, $r_1=r_2=1/2$ and the dominant off-diagonal annihilation gives $\langle\sigma_{\rm eff}v\rangle\simeq\langle\sigma_{12}v\rangle/2$, recovering Eq.~\eqref{eq:boltzmann}. The keV-scale splittings relevant for nuclear scattering are therefore negligible for the relic abundance of TeV-scale dark matter. 

Above the keV scale, the relic density calculation remains unaffected until splittings of $\mathcal{O}(100\,\mathrm{GeV})$, when the system begins a split Majorana regime, including the $\mathcal{O}(\mathrm{TeV})$ splittings associated to a widely split Majorana spectrum. In this region, the heavier Majorana state becomes Boltzmann suppressed and the lightest state needs to saturate the relic density. A quantitative analysis of this regime lies beyond our scope. However, note that in this regime the relic abundance is controlled by the diagonal axial interactions of the lightest Majorana state, whose annihilation into SM fermions is predominantly $p$-wave. We then expect the correct relic abundance to require larger gauge couplings, lighter $Z'$ or closer proximity to the resonance, making electroweak and collider bounds potentially more restrictive. Therefore, we expect this regime to preserve qualitatively the testability of the model and be accessible to future $Z'$ searches.

\subsection{Resonance enhancement and perturbativity}\label{sec:resonance}

For $M_{Z'}$ close to  $2m_\psi$, the resonance enhancement helps raise the annihilation rate to more easily reproduce the observed relic abundance. However, note that, in contrast to alternative dark matter constructions (see e.g. \cite{Arcadi:2014lta,Klasen:2016qux,DiMauro:2023tho}), the lower bound in Eq.~\eqref{eq:floor} prevents us from exploiting smaller DM-mediator couplings compensated by a closer fine-tuning with the pole. Nevertheless, in this section we develop a quantitative measure of the resonance assistance still reachable within our model, that we use to identify the regions of our parameter space that most rely on the enhancement provided by the proximity of $M_{Z'}$ to  $2m_\psi$. 

Note that resonant annihilation does not necessarily implies fine-tuning. A relatively broad resonance can provide substantial enhancement over a wide range of masses, without requiring a particularly precise alignment between two independent mass parameters. However, increasing the width by increasing $g_3$ (or $g_{12}$ in the small $g_3$ limit) comes at the price of approaching a regime where perturbative calculations become less reliable. This competition is precisely what motivates combining resonance assistance with perturbativity. To represent these two considerations in the numerical analysis, we introduce the dimensionless measure
\begin{align}
 &\Delta=\Delta(g_3)\times \Delta(g_{12}) \times \Delta(m_\psi)\,, \\[5pt] 
& \Delta(m_\psi) =
\left(
\frac{|M_{Z'}-2m_\psi|+\Gamma_{Z'}}
     {M_{Z'}+\Gamma_{Z'}}
\right)^2 , 
\qquad 
  \Delta(g_i)=\frac{1}{1+\exp[(g_i-g_*)/\sigma_g]}\,, \label{eq:tuning}
 \end{align} 
where $\Gamma_{Z'}$ denotes the on-shell $Z'$ width, $g_*=3$,
 and $\sigma_g=0.11$.
The function $\Delta(g)$ is a smooth step function, centred around $g_*$, that penalises large values of the coupling:  for $g_i=\{2.5,3.0,3.5\}$ we get $\Delta(g_i)=\{0.99,0.5,0.01\}$. Motivating  $\Delta \gtrsim 1\%$, as we shall do in Sect.~\ref{sec:results}, penalises $g_{12,3} \gtrsim 3.5$, in agreement with the usual perturbativity criteria $g^2_{12,3} \lesssim 4\pi$.

The  function $\Delta(m_\psi)$ suppresses the case of close alignment between $m_\psi$ and $M_{Z'}/2$
when $\Gamma_{Z'} \ll M_{Z'}$.  More precisely, the resonance enhancement occurs for two values of $m_\psi$ slightly above or below $M_{Z'}/2$.
If these two solutions are such that $|2 m_\psi  - M_{Z'} | \lesssim  \Gamma_{Z'}$, then  for a 
narrow width
\begin{equation}
\Delta(m_\psi \approx M_{Z'} /2)
 \approx \left(\frac{\Gamma_{Z'}}{M_{Z'}}\right)^2\,.
 \label{eq:Delta1}
\end{equation}
On the other hand, if at least one of the two solutions is such that 
$|2 m_\psi  - M_{Z'} | = n \Gamma_{Z'}$, with  $n\gg1$, then $\Delta(m_\psi)$ is enhanced by a factor $n^2$ 
with respect to the value in Eq.~(\ref{eq:Delta1}).

We stress that $\Delta$ is just a heuristic indicator: small values of $\Delta$ signal either a strongly resonance assisted configuration in the mass spectrum or a large gauge coupling close to perturbativity limits. Therefore, its aim is not to quantify the fine-tuning of the underlying parameters of the theory, but rather to identify how strongly the phenomenological viability of the model relies on resonance enhancement or on the proximity to the non-perturbative regime.

\section{Nuclear scattering } \label{sec:dd}
\subsection{Effective couplings} \label{sec:dd_couplings}

At nuclear recoil energies, the leading coherent interaction in the Dirac limit is
\begin{equation}\label{eq:ddoperator}
 \mathcal L_{\rm eff}=\sum_{q=u,d}C_q(\bar\psi\gamma_\mu\psi)(\bar q\gamma^\mu q),
 \qquad C_p=2C_u+C_d,\quad C_n=C_u+2C_d\,.
\end{equation}
The coefficients receive contributions from direct $Z'$ exchange, mixing-induced $Z$ exchange, and loops. The second contribution follows from the Higgs coupling in Eq.~\ref{eq:LZprime}, leading to the following operator when the $Z'$ is integrated out at tree-level,
\begin{equation}
 \mathcal L_{\rm eff}\supset C_{H\psi}(\bar\psi\gamma_\mu\psi)
 (H^\dagger i\overleftrightarrow D^\mu H),
 \qquad C_{H\psi}=-\frac{g_3^2}{8M_{Z'}^2}. \label{eq:higgs}
\end{equation}
Using $H^\dagger i\overleftrightarrow D_\mu H=-g_Zv^2Z_\mu/2+\cdots$, with $g_Z=\sqrt{g_L^2+g_Y^2}$, and subsequently integrating out the $Z$, we obtain
\begin{align}
 C_q&=C_q^{Z'}+C_q^Z+C_q^{\rm loop}, \label{eq:cq}\\
 C_q^{Z'}&=\frac{g_Y^2g_3^2}{4M_{Z'}^2(g_3^2-g_Y^2)}\frac{Y_{q_L}+Y_{q_R}}2,
 &C_q^Z&=-\frac{g_3^2}{4M_{Z'}^2}\left(\frac{T_3^q}{2}-Q_q\sin^2\theta_W\right)\,. \label{eq:cq_Z}
\end{align}
Here $g_L$ is the weak gauge coupling, $T_3^q$ is the weak isospin of the left-handed quark, and $Q_q$ its electric charge. The leading third-family loop corrections follow from the matching and running described in Ref.~\cite{Demetriou:2025ewa}; their interference with both tree contributions must be retained.

Note that the operator in Eq.~\eqref{eq:higgs} is similar to the SMEFT Higgs-fermion operators $Q_{Hf}$, highly relevant for the electroweak precision phenomenology of the gauge boson. It induces an effective $Z$ boson coupling for the dark fermion suppressed by the heavy $Z'$ mass, just like $Q_{Hf}$ induces modifications of $Z$ boson couplings to SM fermions. Beyond the operator description, the same effect is captured through $Z-Z'$ mass mixing due to the fact that the Higgs is charged under $U(1)_{Y_3}$ and consequently under the broken generators, see \cite{FernandezNavarro:2023rhv}. Any symmetry of flavour deconstruction will contain gauge bosons coupled to the Higgs if it explains fermion mass hierarchies, and we expect the same qualitative effect to appear whenever the dark matter portal proceeds through such deconstruction bosons. Couplings to the Higgs could be avoided instead if the dark matter portal proceeds through a deconstruction that does not affect the Higgs, such as less minimal options involving deconstructed $U(1)_{{(B-L)}_i}$ factors \cite{Davighi:2023iks,Barbieri:2023qpf,FernandezNavarro:2025zmb}.

Consequently, the induced $Z$ contribution is particularly relevant in the third-family-aligned regime. It grows as $g_3^2/M_{Z'}^2$ and carries no loop suppression, so reducing the direct coupling to light quarks does not eliminate nuclear scattering. Numerically, however, the structure of the SM $Z$ couplings in $C^Z_q$ leads to weaker nuclear scattering than that induced by $C^{Z'}_q$ at similar gauge couplings, so third-family alignment remains phenomenologically less constrained than light-family alignment. As we have highlighted the same Higgs current modifies electroweak observables, linking these two probes of the model.

\subsection{Direct detection}
In direct-detection experiments, we measure the nuclear recoil of a target nucleus. In our model the leading process for this is the inelastic scattering with dark matter, $\chi_1 A\to\chi_2 A$, which becomes elastic in the Dirac limit. This process is characterized by the differential event rate per unit detector mass. For a given nuclear species
\begin{align}\label{eq: Rateevent}
    \frac{dR_A}{dE_R}&=\frac{\rho_\psi}{m_A m_\psi}
 \int_{v\geq v_{\min}}d^3v\,f_{\rm lab}(\mathbf v)\,v\,
 \frac{d\sigma_A}{dE_R}\,,
\end{align}
where $\rho_\psi=0.3\, \mathrm{GeV}/\mathrm{cm}^3$ is the local dark-matter density, and $f_{\rm lab}$ is the velocity distribution in the lab frame, which we take to be that of the standard halo model, truncated  at the escape velocity $v_{\mathrm{esc}}\simeq\,544 \mathrm{km/s}$.

Since the leading $\psi$ coupling to the $Z'$ is vectorial, the interaction is spin-independent. However, our DM is isospin-violating, i.e.~$C_p\neq C_n$, so comparison with experimental limits quoted for isospin-conserving interactions requires a target-dependent conversion~\cite{Lewin:1995rx,Smith:2001hy, Feng:2011vu}. The coherent differential cross section for a nucleus with atomic number $Z$ and mass number $A$ reads
\begin{align}
    \frac{\mathrm{d\sigma_A}}{{\mathrm{d}E_R}}= \frac{m_A}{2\pi v^2}[Z C_p+(A-Z)C_n]^2 F_{A}^2(q),\qquad q= \sqrt{2m_{A}E_R}\,. \label{eq:sigma_delta}
\end{align}
where we use the Helm form factor, $F_A(q)=3j_1(qR_1)/(qR_1)\exp[-q^2s_H^2/2]$, with nuclear radius parameter $R_1$ and skin thickness $s_H$~\cite{Lewin:1995rx}. The total recoil rate is obtained by summing over the xenon isotopes, weighted by their mass fractions, as detailed in Appendix \ref{app:inelastic}.

In Eq.~\eqref{eq: Rateevent}, we must integrate over the velocities available in the halo. In the pseudo-Dirac limit, inelastic scattering is not always kinematically possible. Assuming that the local dark-matter population consists of the lighter state, the minimum incident speed needed to produce a recoil energy $E_R$ is~\cite{Smith:2001hy}
\begin{equation}\label{eq:vmin}
 v_{\min}(E_R)=\frac{m_AE_R/\mu_A+\delta}{\sqrt{2m_AE_R}}.
\end{equation}
Here, $\mu_A=m_A m_\psi/(m_A+m_\psi)$ is the
DM--nucleus reduced mass, evaluated with $m_1\simeq m_\psi$. Scattering is kinematically possible only if $\delta\leq\mu_Av_{\max}^2/2$, where $v_{\max}\simeq776\, \mathrm{km/s}$ is the maximum halo speed in the detector frame. Consequently, increasing the splitting restricts the accessible halo population and shifts the recoil spectrum.

The splitting therefore changes direct detection without appreciably changing freeze-out. Our upscattering analysis assumes that the heavier state has decayed or been depleted, instead a surviving population would also permit exothermic downscattering. Subleading elastic interactions, including diagonal axial couplings away from maximal mixing and scalar or loop effects, are distinct from the leading transition considered here. Further details on the inelastic calculation are given in Appendix \ref{app:inelastic}

Finally, the expected number of events in the experiment is obtained by integrating the recoil spectrum over the energy range accessible to the experiment. A more precise analysis would require including the detector response, which can be accounted for through the efficiency factor reported by the experimental collaboration. In the Dirac limit, it is convenient to define an effective xenon-normalised spin-independent cross section by matching the isotope-averaged zero-momentum nuclear cross section to that of an isospin-conserving interaction,
\begin{equation}
\sigma_{\rm Xe}^{\rm eff} =
\frac{\mu_n^2}{\pi}
\frac{\sum_i \eta_i \mu_{A_i}^2
      [Z C_p+(A_i-Z)C_n]^2}
     {\sum_i \eta_i \mu_{A_i}^2 A_i^2} \, .
\end{equation}
Here, $\mu_n=m_N m_\psi/(m_N+m_\psi)$ is the
DM--nucleon reduced mass, $\mu_{A_i}$ is the
DM--nucleus reduced mass for isotope $i$, and
$\eta_i$ denotes its number abundance, with the numerical inputs given in Appendix \ref{app:inelastic}. We also use $\sigma_{\rm Xe}^{\rm eff}$ to characterise the interaction strength in the pseudo-Dirac regime, while the corresponding experimental bounds are obtained from the inelastic recoil spectrum.

\section{Complementary mediator searches}

In this section, we briefly describe the complementary $Z'$ 
phenomenology that can test the model beyond the direct detection of the dark fermion.

\subsection{Electroweak precision}

As anticipated in Section~\ref{sec:dd_couplings}, the coupling of the $Z'$ to the Higgs induces tree-level modifications of electroweak precision observables (EWPO), while couplings to fermions can induce modifications through SMEFT RGE. Integrating out the $Z'$ at tree-level, we obtain the following 
Wilson coefficients in the Warsaw basis, using the couplings defined in Section~\ref{sec:couplings},
\begin{equation}
    C_{Hf}^{(1)} = -\frac{g_H g_f}{M_{Z'}^2}\,, \qquad
    C_{HD} = -\frac{2g_H^2}{M_{Z'}^2}\,, \qquad
    C_{H\Box} = -\frac{g_H^2}{2M_{Z'}^2}\,, \qquad
    C_{ff'} = -\frac{g_f g_{f'}}{(1+\delta_{ff'})M_{Z'}^2}\,,
\end{equation}
where the superscript $(1)$ applies to the left-handed fermion  doublets, and $\delta_{ff'}$ is the Kronecher delta such that each pair of chiral fermion currents in the four-fermion operators is counted only once. Note that $f^{(')}=q, \ell,u,d,e$, and flavour indexes are also included. Flavour-violating operators are also generated, but protected by an approximate $U(2)^5$ flavour symmetry. As a consequence, flavour observables have been found subleading to $Z$-pole modifications \cite{Davighi:2023evx}, with even the stronger flavour bound originating from $B_s\to \mu \mu $ being weaker than an estimated bound from the $\rho$ electroweak parameter \cite{FernandezNavarro:2023rhv}. We therefore neglect flavour observables in our global analysis.

We evolve the Wilson coefficients from the $Z'$ mass scale down to the electroweak scale using \texttt{wilson} \cite{Aebischer:2018bkb} and perform a $\chi^2$ fit to the 19 non-redundant $Z$-pole observables implemented in \texttt{flavio} \cite{Straub:2018kue}, together with the $W$ boson mass. We account for the experimental correlations and the uncertainties in the SM predictions, defining our global EWPO exclusion at 95\% CL relative to the SM fit.

For large $g_3$, the global bound is dominated by the modification of $Z\to \tau_R\tau_R$, followed by the modification of the $W$ mass. Conversely, for $g_3$ approaching $g_Y$, the bound is dominated by the modification of $Z\to e_R e_R$. In both cases, right-handed charged leptons dominate due to their larger hypercharge factors. We find very good agreement with the electroweak exclusion curve reported in Ref.~\cite{Davighi:2023evx}.

The EWPO turn out to be the leading probe of the model in the large $g_3$ region, together with elastic dark-matter tests for small splittings. 
Therefore, of particular interest for our model are the
improvements of EWPO expected in the future, specifically at FCC-ee, that promises a dramatic improvement in this area~\cite{deBlas:2025gyz}. To this purpose, we repeat the fit assuming the projected experimental  uncertainties and central values coinciding with the SM predictions. Since the sensitivity of these measurements to new physics also relies on the progress in the theoretical uncertainties in predicting the SM values of the EWPO, we adopt separately the conservative and aggressive scenarios of Ref.~\cite{Greljo:2026ewo}. We profile over the SM input parameters using their projected independent determinations, therefore retaining the correlations induced among the electroweak precision observables. 

\subsection{Collider searches}\label{sec:collider}

Our $Z'$ has irreducible couplings to SM quarks and decays copiously to SM leptons due to their larger hypercharge factors. Its most relevant collider signatures are then dilepton resonances.

We compute the production cross section of the $Z'$ using \texttt{MadGraph5\_aMC@NLO} \cite{Alwall:2014hca}, and apply the narrow-width approximation using the branching ratios with the couplings in Section~\ref{sec:couplings}. Importantly, we obtain that the branching fraction of the $Z'$ into dark fermions never exceeds $5.4\%$ across all the parameter space, affecting the bounds on $M_{Z'}$ at sub-percent level, and can therefore be safely neglected. We find the narrow-width approximation accurate in the region where these bounds compete with EWPO, while exclusions in the $g_3\lesssim0.38$ region become less accurate but are shown for illustration. We compare our predictions with the latest Run 3 light dilepton limits reported by ATLAS and CMS \cite{ATLAS:2026nqc,CMS:2026xoc}, taking 
into account their dependence on the relative width of the 
resonance and, in the case of ATLAS, the definition of the 
fiducial cross section. We do not include limits on ditau searches, which are only relevant in the large $g_3$ where EWPO dominate. We have cross-checked our dilepton exclusions with an independent calculation based on \texttt{HighPT} \cite{Allwicher:2022mcg}, finding excellent agreement.

Ref.~\cite{Davighi:2023evx} instead obtained stronger dilepton bounds. For reference, using the same Run 2 datasets and EWPO exclusions, we obtain $M_{Z'}\gtrsim 3.4\,\mathrm{TeV}$ while Ref.~\cite{Davighi:2023evx} obtains $M_{Z'}\gtrsim 4.2\,\mathrm{TeV}$. We were able to reproduce their exclusion curve within percent accuracy using \texttt{HighPT} and fixing the relative width of the $Z'$ to $0.6\%$.\footnote{We thank Ben Stefanek for confirming that a fixed very narrow width was assumed in the analysis of Ref.~\cite{Davighi:2023evx}.}
Instead, in our analysis we account for the physical width of the $Z'$, which never falls below $1.7\%$ of its mass and can increase substantially in the large and small $g_3$ limits. Conversely, the weaker LHC bounds $M_{Z'}\gtrsim2.8\,\mathrm{TeV}$ reported by the European Strategy for Particle Physics~\cite{deBlas:2025gyz} originate from an EFT treatment of Drell--Yan processes, which is not reliable when the $Z'$ resonance is kinematically accessible at the LHC.

These dilepton searches become particularly relevant in the regime of small $g_3$, where the $Z'$ couples more strongly to the light families, providing a complementary test of the model to the electroweak precision measurements. Therefore, we estimate the prospects of dilepton searches at FCC-hh as an illustrative example, assuming $\sqrt{s}=85$~TeV and an integrated luminosity of $20~{\rm ab}^{-1}$. Following Ref.~\cite{Thamm:2015zwa}, we use the SM Drell--Yan cross section to identify the masses at FCC-hh for which the expected number of background events coincides with that at the masses tested by CMS. The expected CMS limits on the dilepton cross section can then be extrapolated to these larger masses by rescaling them by the inverse ratio of the integrated luminosities, retaining their dependence on the relative width of the resonance. We compare the resulting limits with the dilepton cross section of our $Z'$ computed at $\sqrt{s}=85$~TeV, to obtain the illustrative FCC-hh projection curve.

\section{Phenomenology}\label{sec:results}

\begin{figure}[t]
\centering
\includegraphics[width=.49\textwidth]{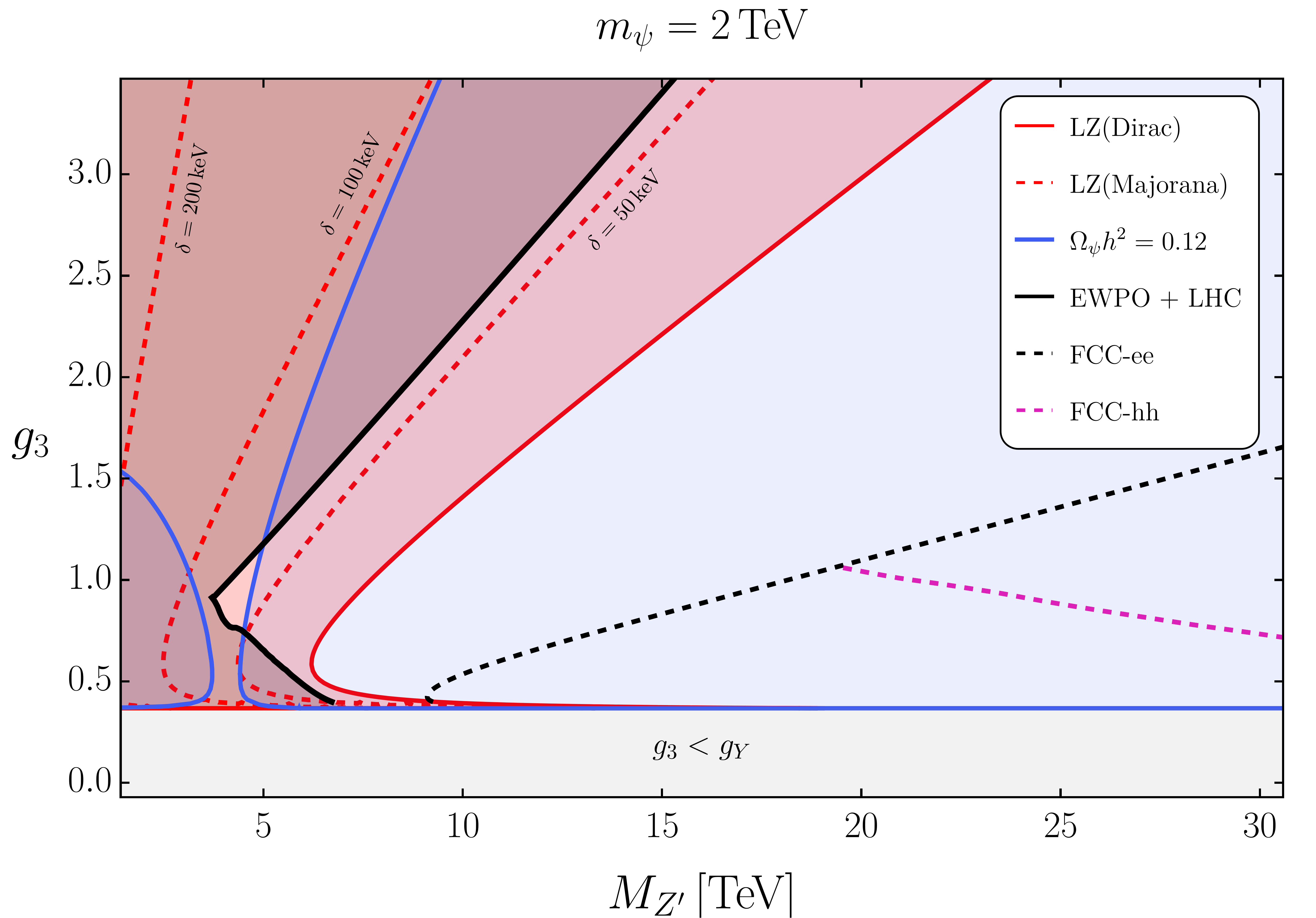}\hfill
\includegraphics[width=.49\textwidth]{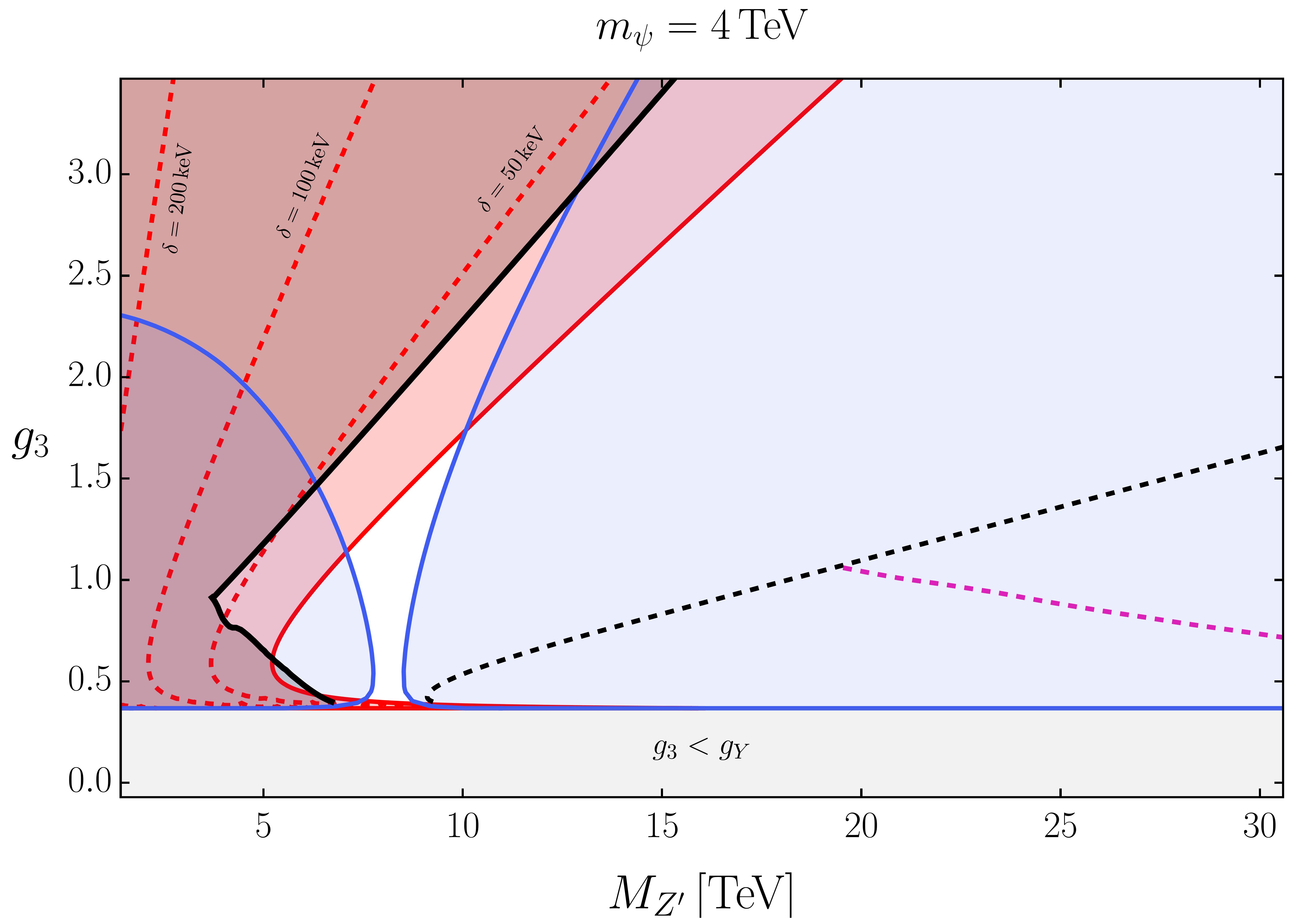}\\[1ex]
\includegraphics[width=.49\textwidth]{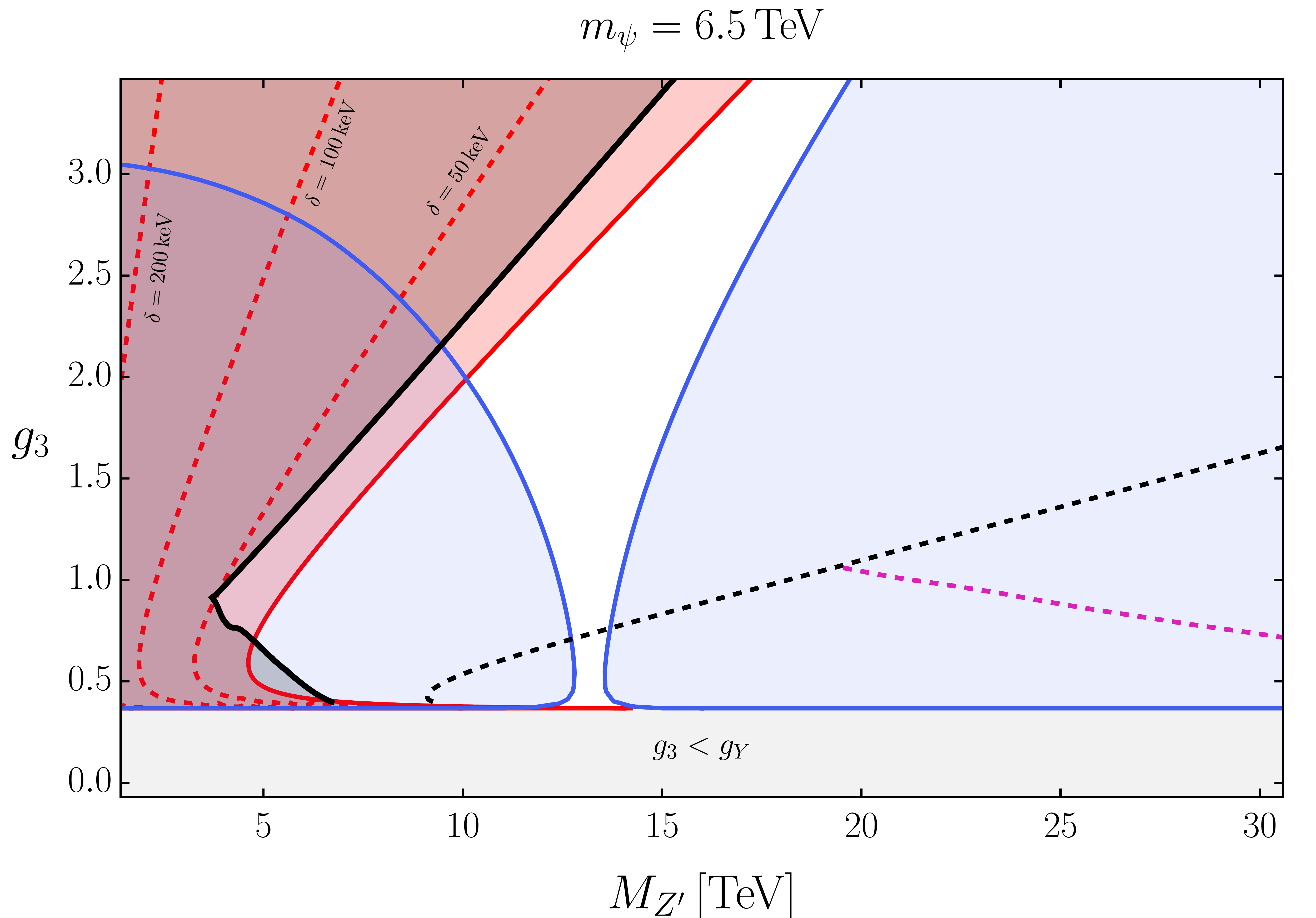}\hfill
\includegraphics[width=.49\textwidth]{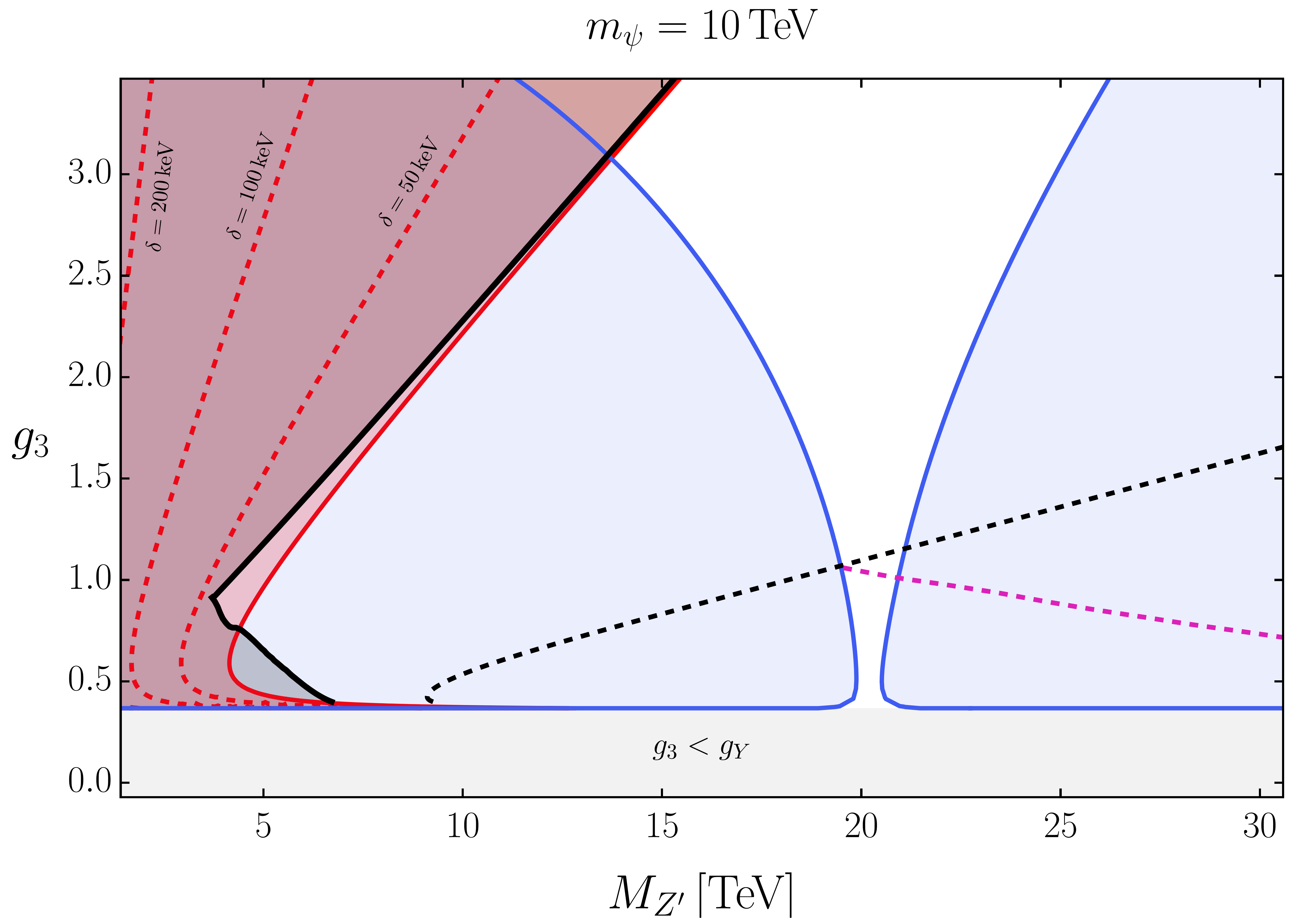}
\caption{Complementary constraints in the $(M_{Z'},g_3)$ plane for four representative values of the dark-matter mass, $m_\psi=2,~4,~6.5,~10\TeV$. The blue contours reproduce the observed relic abundance, with the blue-shaded region corresponding to overabundance. The solid red curves denote the current direct-detection bounds \cite{LZ:2026axp} for elastic-scattering (excluded region shaded in red),  while dashed red curves indicate the relaxation of the bounds assuming inelastic scattering for  $\delta=50,~100,~200$~keV. The grey shading denotes current electroweak/collider bounds, while the dotted black and magenta curves indicate the projected sensitivities at FCC-ee (conservative scenario) and FCC-hh, respectively. 
\label{fig:constraints}}
\end{figure}

Following the methodologies outlined in the previous sections, in 
Figure~\ref{fig:constraints} we present combined constraints in the $(M_{Z'},g_3)$ plane for representative values of the dark-fermion mass.
The different contours in those plots can be summarised as follows.

\paragraph*{Relic abundance.} As anticipated, the annihilation cross section,
which controls the relic abundance, is most efficient for $M_{Z'} \approx 2m_\psi$. On either side of the resonance one finds two branches that satisfy the observed relic density: a right branch for heavier mediators $M_{Z'}>2m_\psi$ and a left branch for lighter mediators $M_{Z'}<2m_\psi$. At fixed $m_\psi$, decreasing $M_{Z'}$ eventually renders the annihilation rate weakly dependent on the mediator mass and the left branch becomes almost flat, while increasing $M_{Z'}$ along the right branch continues to suppress the annihilation rate as we approach the contact-interaction regime. In the large $g_3$ region, freeze-out occurs predominantly through annihilations into third-family fermions. As we reduce $g_3$, the annihilation increasingly relies on resonance enhancement, until $g_{12}$ starts growing through the matching condition \eqref{eq:matching}. Freeze-out then occurs predominantly through annihilation into light-family fermions, departing again from the resonance as we approach $g_3\simeq g_Y$, while $g_3<g_Y$ is forbidden by the matching condition.  As $m_\psi$ increases, the two branches approach each other around $M_{Z'}\approx 2m_\psi$, reflecting the increasing reliance on resonance enhancement to compensate for the overall suppression of the annihilation cross section. However, the irreducible couplings and finite width of the mediator limit the attainable resonance enhancement, ultimately setting an upper bound on the dark-matter mass. These observations explain the shape of the blue contours centered around $M_{Z'}\approx 2m_\psi$ in each plot. The observed DM abundance is reproduced along the contours themselves, the blue-shaded region is excluded due to DM overproduction, while outside this region our model would produce only a fraction of the observed DM abundance.

\paragraph{Direct DM searches.}
The regions excluded by direct detection bounds in the elastic case (i.e.~negligible Majorana masses) are illustrated by the red regions. In the large $g_3$ region, direct detection proceeds mostly through the induced $Z'$--$Z$ mixing, i.e.~via the effective coupling~$C^Z_q$ in \eqref{eq:cq_Z}, while in the small $g_3$ limit it proceeds through the direct couplings of the $Z'$ to light fermions (i.e.~via~$C^{Z'}_q$). The numerical structure of the SM $Z$ couplings in $C^Z_q$ leads to weaker nuclear scattering compared to $C^{Z'}_q$, 
hence, despite $Z'$--$Z$ mixing, the
alignment to the third family still leads to weaker direct detection constraints, in qualitative agreement with the observation of Ref.~\cite{Demetriou:2025ewa}.
The modifications of these regions in the Majorana cases, for a series of reference mass splitting, are indicated by the 
dotted red curves. As can be seen, for $m_\psi=2\TeV$ there is no region  compatible with relic abundance if elastic scattering is allowed, while a tiny region for $g_3\approx 1$ opens up for $\delta \gtrsim 100$~keV. For larger $m_\psi$ values, the preference for larger $M_{Z'}$ allow more compatibility between relic abundance and direct-detection constraints, and from $m_\psi=4\TeV$ and above there is compatibility also in the case of  elastic scattering. 

\paragraph{Mediator searches.}
Electroweak precision and collider constraints on the $Z'$ mediator, being essentially independent from the value of $m_\psi$, are identical in the four panels of Figure~\ref{fig:constraints}. At present, these constraints are subleading vs.~direct detection constraints in the Dirac case, at least up to $m_\psi \lesssim$~10 TeV, but they already significantly restrict the allowed parameter space in the Majorana case. In the future, FCC-ee and FCC-hh would have a major and complementary impact: at large $g_3$, precise measurements of the $Z$-pole observables at FCC-ee provide a particularly sensitive probe of the model. Towards the opposite limit, $g_3\to g_Y$, the increasing light-quark and charged-lepton couplings imply enhanced sensitivity via dilepton production at FCC-hh. Crucially, both probes retain their sensitivity even for mass splittings large enough to kinematically forbid nuclear scattering in xenon.

\begin{figure}[t]
\centering
\includegraphics[width=1.03\textwidth]{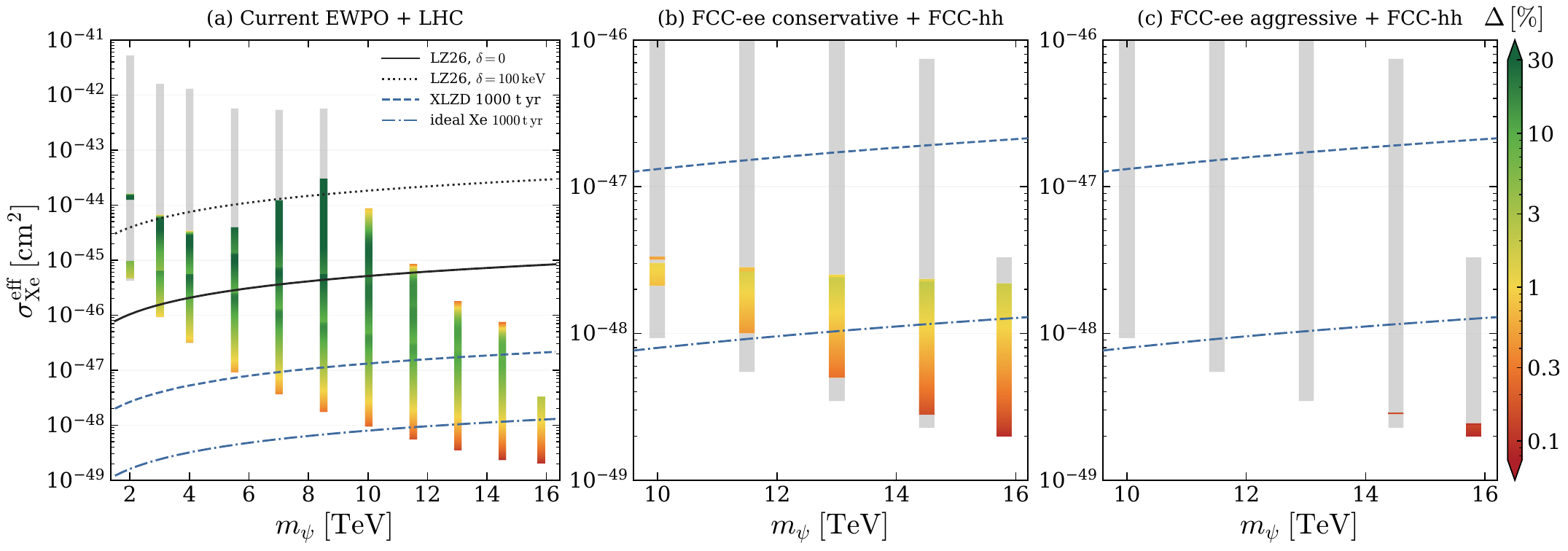}
\caption{Projections in the $(m_\psi,\sigma_{\rm Xe}^{\rm eff})$ plane of points satisfying the observed relic abundance, colour-coded according to the largest value of the tuning measure $\Delta[\%]$, as discussed in Sect.~\ref{sec:resonance}. The solid black curve shows the LZ elastic direct-detection bound ($\delta=0$) \cite{LZ:2026axp}, with allowed cross sections below the corresponding curves. The dotted black curve shows the inelastic bounds for $\delta=100$~keV, while dashed and dash-dotted blue lines show projections in the elastic limit for XLZD \cite{XLZD:2024nsu} and an idealized Xenon experiment with negligible backgrounds. Grey-shaded points are excluded by current EWPO-LHC limits (left panel), or by the combined projections of FCC-ee conservative+FCC-hh (middle panel) and FCC-ee aggressive+FCC-hh (right panel).
}\label{fig:global}
\end{figure}

\medskip

The common origin of the different processes (annihilation in the early universe, direct detection, and mediator signatures), and the small number of free parameters, makes the combination of all constraints particularly predictive. Fixing the relic abundance selects a surface in $(m_\psi,M_{Z'},g_3)$ on which nuclear scattering and mediator observables are correlated. Figure~\ref{fig:global} is intended to display its projection onto the direct-detection cross-section--mass plane, showing the effect of both current and future electroweak/collider experiments, and taking into account the fine-tuning and perturbativity measure $\Delta$ defined in  Sect.~\ref{sec:resonance}. For lower masses, the restriction of the allowed range is dictated mainly by the tension between obtaining sufficient annihilation and satisfying the mediator or direct-detection bounds, as illustrated in Fig.~\ref{fig:constraints}. Therefore, current bounds require $m_\psi\gtrsim2\,\mathrm{TeV}$ in the Majorana case and $m_\psi\gtrsim3\,\mathrm{TeV}$ in the Dirac case. At higher masses, larger couplings or resonance enhancement are increasingly required, and eventually the theory is unable to achieve the observed relic density, setting an upper bound $m_\psi\lesssim16\,\mathrm{TeV}$ (or $M_{Z'}\lesssim32\,\mathrm{TeV}$) as shown in Figure~\ref{fig:global}.

Taking into account the tuning and perturbativity measure $\Delta$, we set our theoretical preference at $\Delta\gtrsim 1\%$ to 
define the ``natural'' phase-space  region
(points shown with increasingly green colour in Figure~\ref{fig:global}). The points with $\Delta\lesssim1\%$, indicated in orange/red
in Figure~\ref{fig:global}, are those requiring a strong resonance alignment and/or couplings closer to perturbativity limits. At fixed $m_\psi$, points with smaller cross sections are increasingly resonance-assisted, while those with the largest cross sections eventually approach the perturbativity limits. Close to the upper mass limit, the available parameter space becomes increasingly restricted to configurations with $\Delta\lesssim1\%$. Nevertheless, the model does not allow arbitrarily strong resonance tuning to compensate for arbitrarily small gauge couplings, in contrast to alternative resonant dark matter models, as a consequence of the matching condition with SM hypercharge.

Future projections in Figure~\ref{fig:global} provide a clear illustration of the testability of the model with next-generation xenon experiments, as well as future colliders. As can be seen, the low-mass region and a significant part of the natural parameter space would be well covered by future direct-detection experiments in the regime of elastic scattering, such as XLZD \cite{XLZD:2024nsu}. To fully test the elastic region, one would need a Xenon detector sensitive to $\sigma^{\mathrm{eff}}_{\mathrm{Xe}}\simeq 2\times10^{-49}\,\mathrm{cm^{2}}$ for $m_\psi\simeq 16\,\mathrm{TeV}$. This is challenging even for an idealised xenon experiment with an exposure of $1000~\mathrm{t\,yr}$ and negligible
backgrounds, which would nevertheless cover essentially all the natural parameter space with $\Delta\gtrsim1\%$. Complementary to direct detection, the combination of FCC-ee and FCC-hh observables offers the possibility of testing the model independently of the DM mass splitting.
For illustration, adopting the conservative FCC-ee scenario leaves only points with $\Delta\lesssim2\%$ untested, while in the aggressive scenario only the most tuned configurations with $\Delta\lesssim0.15\%$ could survive, essentially completely testing the model.

\medskip

\begin{figure}[t]
\centering
\includegraphics[width=.49\textwidth]{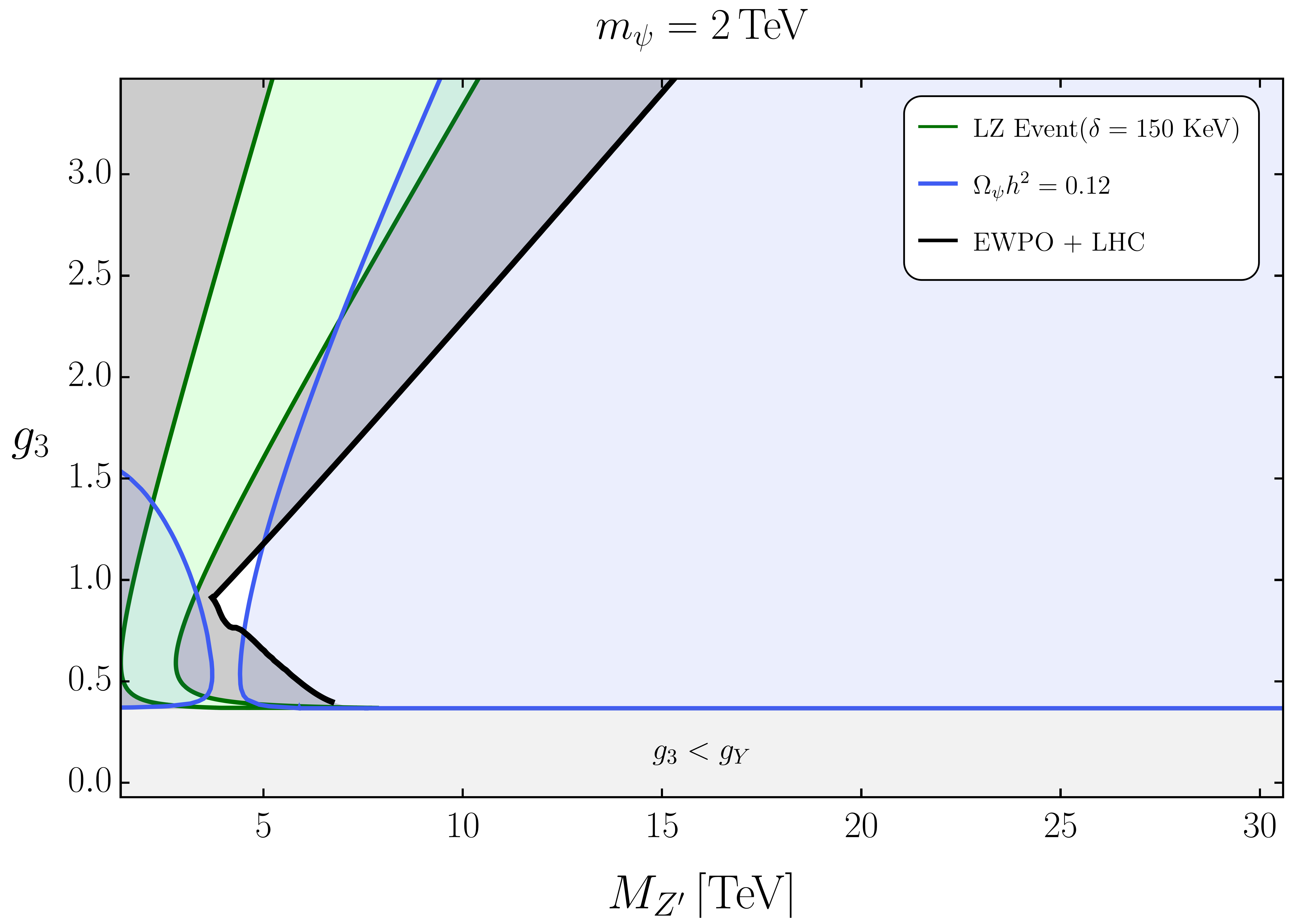}\hfill
\includegraphics[width=.49\textwidth]{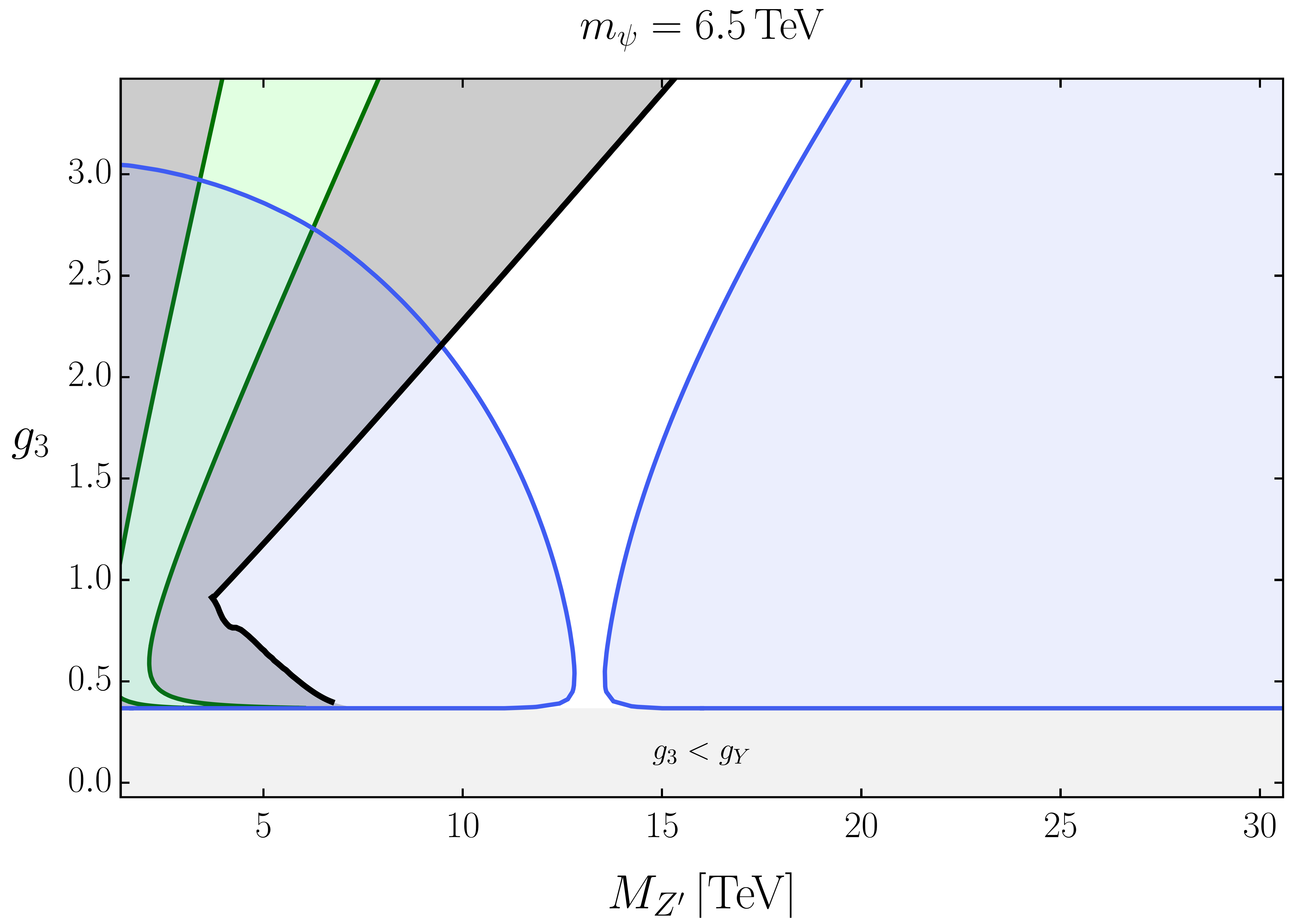}
\caption{Interpretation of the high-recoil LZ candidate in the $(M_{Z'},g_3)$ plane for $m_\psi=2$ and $6.5\TeV$, assuming a mass splitting $\delta=150,\mathrm{keV}$. The green bands indicate the parameter regions corresponding to the preferred cross-section interval reported by LZ, extrapolated to the indicated DM masses. Grey and blue shading have the same meaning as in Fig.~\ref{fig:constraints}.}\label{fig:lzevent}
\end{figure}

To conclude this section, we analyse how our model compares with the anomalous event recently reported by the LZ collaboration~\cite{LZ:2026axp}.
The extended-energy analysis by LZ reported a nuclear-recoil candidate near $248\,\mathrm{keV}$, with a global significance of $2.6\sigma$ across the tested signal models, which could be interpreted as due to inelastic-DM scattering (see e.g.~\cite{DiMauro:2026ldr}). In our model, splittings of order $100\,\mathrm{keV}$ can enhance the relative fraction of high-energy recoils while leaving the thermal abundance essentially unchanged, making the pseudo-Dirac regime a natural setting for a possible interpretation of this event.

Figure~\ref{fig:lzevent} shows the preferred region to explain the LZ event in the $(M_{Z'},g_3)$ plane for two representative values of $m_\psi$. For an inelastic interpretation based on spin-independent interactions, achieving a local significance larger than $2\sigma$ requires sizeable splittings $\delta\gtrsim150\,\mathrm{keV}$. We then set $\delta=150\,\mathrm{keV}$ and extrapolate the preferred cross-section interval reported by LZ at $m_\psi=1\TeV$ to higher masses using the approximate rate scaling $R\propto1/m_\psi$. As can be seen, for $m_\psi=2$~TeV and $g_3\gtrsim2$, the interpretation of the LZ event can be made compatible with the observed relic abundance; however, this region is completely excluded by current EWPO bounds. As can be deduced by comparing Fig.~\ref{fig:lzevent} and Fig.~\ref{fig:constraints}, our model could yield observable inelastic DM scattering rates compatible with the current mediator bounds for $\delta\lesssim50\,\mathrm{keV}$. However, the corresponding recoil spectrum is peaked at significantly lower energies than that of the observed LZ event.

\section{Conclusions}\label{sec:conclusions}

Flavour deconstruction is a motivated framework to address the flavour structure of the SM and realise flavour-protected new physics at the TeV scale. Separately, weakly interacting dark-matter candidates are motivated experimental targets that require a stabilising symmetry, a portal to the SM for thermalisation and, ideally, a motivated BSM origin. In this paper, we have shown how these two frameworks can mutually complement each other: flavour deconstruction provides a residual gauge parity that ensures dark-matter stability \textit{at all orders} in the effective theory, together with a gauge mediator that provides a predictive portal to the SM. Conversely, the requirement of reproducing the observed thermal relic abundance forces the scale of flavour deconstruction to lie within the multi-TeV regime, making its dynamics experimentally testable.

We have realised this complementarity by constructing a minimal model featuring flavour-deconstructed hypercharge. The dark-matter candidate is a vector-like fermion with opposite charges under the flavour-dependent $U(1)$ groups, whose stability is ensured by the residual discrete gauge symmetry preserved by the same scalar fields responsible for the Yukawa hierarchies. Its interactions with the SM are mediated by the 
massive $Z'$ gauge boson associated with the breaking of the flavour-deconstructed gauge group down to the SM. The resulting theory is highly predictive: the DM-mediator coupling cannot be made arbitrarily small due to the matching condition to SM hypercharge, while the masses of the dark fermion and the mediator are bounded from above by the relic-density requirement, and both direct detection and mediator searches complement each other to ensure testability. Although the model can benefit from resonant enhancement of the annihilation cross section, the gauge matching prevents arbitrarily small couplings from being compensated by increasingly precise alignment with the resonance, avoiding a decoupling loophole present in other resonant dark-matter models.

After imposing the existing direct-detection constraints, together with the mediator bounds from electroweak precision observables and LHC searches, the correct relic abundance requires a dark-matter mass in a well-defined window between 2 and 16 TeV, as illustrated in Figure~\ref{fig:global}. We have introduced a heuristic measure accounting for resonance enhancement and perturbativity to identify the regions of parameter space less reliant on either of these effects. In the limit of negligible Majorana masses, a large fraction of the motivated parameter space can be tested by the next generation of large-scale noble-gas direct-detection experiments, such as XLZD. The same field content permits small Majorana masses, which relax the direct-detection bounds and allow for lighter dark matter. Even in this regime, the combined FCC program has the potential to fully test the motivated parameter space, through improvements in $Z$-pole measurements in the third-family-aligned region and high-energy dilepton searches in the light-family-aligned region. Achieving the maximum potential of the FCC-ee program to test our model may require enough theoretical improvements to reach the aggressive theory uncertainty scenario (see e.g.~\cite{deBlas:2025gyz}), hence motivating as well further theoretical efforts.

In conclusion, our model provides a particularly minimal, predictive and testable realisation of thermal dark matter in a motivated UV framework, connected with the origin of fermion mass hierarchies and potentially with other shortcomings of the SM such as the electroweak hierarchy problem (see Refs.~\cite{Covone:2024elw,Davighi:2025cqx}). It highlights the importance of a combined experimental program involving direct-detection experiments and future colliders, and provides further motivation for the FCC program as a facility to explore the common origin of dark matter and flavour.

\acknowledgments
We thank Emanuelle Pinsard for useful discussions in the early stage of this project. We also thank Ben Stefanek for clarifying the determination of LHC bounds in Ref.~\cite{Davighi:2023evx} and Alessandro Valenti for providing a preliminary version of Ref.~\cite{Greljo:2026ewo} with its electroweak tables for FCC-ee. This work is supported by the Swiss National Science Foundation, project No. 2000-1-240011. AT is supported in part by the Office of High Energy Physics of the U.S.\ Department of Energy under contract DE-AC02-05CH11231.  AMS is supported by the FPU Programme under Grant FPU23/01639; by Grants CNS2024-154834, PID2022-139466NB-C21, and PID2025-170216NB-I00, funded by the Spanish Research Agency; and by Grant EUR2024-153549, funded by the European Union (NextGenerationEU/PRTR and FEDER/EU). AMS also thanks partial support by the Pauli Center (Zurich).
The authors acknowledge the use of GPT Astra (OpenAI) and Claude Opus 5.5 (Anthropic) for improving manuscript editing and cross-checking computations.
The authors take full responsibility for the content and results of this work.

\appendix
\setcounter{equation}{0}

\section{Semi-analytic relic density} \label{app:relic_density}

In this appendix we collect the formulae entering the semi-analytic treatment of freeze-out used throughout the paper, and quantify its accuracy against the full numerical solution of
the Boltzmann equation obtained with micrOMEGAs. The method retains the full thermal
average of Eq.~(\ref{eq:thermal}), including the resonance, but avoids solving Eq.~(\ref{eq:boltzmann}) numerically.
This makes it well suited to dense scans of the $(m_\psi, M_{Z'}, g_3)$ parameter space.

\paragraph{Relic abundance and evaluation of the annihilation integral.}

With the approximations described in Sec.~\ref{sec:relic}, namely constant $g_{*s}=g_*=106.75$
and neglecting $1/Y(x_f)$ in Eq.~\eqref{eq:Yield}, one has $s_{\rm ent}/(Hx)=\lambda/x^2$ with
$\lambda=\sqrt{\pi/45}\,M_{\rm Pl}\,m_\psi\,g_*^{1/2}$, and the relic density becomes
\begin{equation}
  \Omega_\psi h^2 \simeq 0.12\;
  \frac{\eta_\psi\,\langle\sigma_{\psi\bar\psi} v\rangle_{\rm target}(x_f)}{x_f\,J(x_f)}, \qquad
  J(x_f) \equiv \int_{x_f}^\infty \frac{dx}{x^2}\,\langle\sigma_{\psi\bar\psi} v\rangle(x),
  \label{eq:omega_semi}
\end{equation}
with
\begin{equation}
\eta_\psi = 2, \qquad
  \langle\sigma_{\psi\bar\psi} v\rangle_{\rm target}(x_f)
  = 2.002\times10^{-26}\left(\frac{x_f}{25}\right){\rm cm^3\,s^{-1}} ,
\end{equation}
where $\eta_\psi$ accounts for counting particles and antiparticles together for a Dirac fermion. We fix $x_f = 28$, the typical value returned by micrOMEGAs for $3~{\rm TeV} < m_\psi < 20$~TeV. 

In terms of $z = \sqrt{s}/m_\psi$, the thermal average of Eq.~\eqref{eq:thermal} reads
\begin{equation}
  \langle\sigma_{\psi\bar\psi} v\rangle(x) = \frac{x}{4K_2(x)^2}\int_2^\infty dz\, z^2 (z^2-4)\,
  \sigma_{\rm tot}(m_\psi^2 z^2)\, K_1(xz) \;+\; \sigma v\big|_{Z'Z'} ,
  \label{eq:sigmav_z}
\end{equation}
where $\sigma_{\rm tot}$ contains the $s$-channel processes and the $Z'Z'$ channel is added
separately, as discussed below. Inserting Eq.~\eqref{eq:sigmav_z} into $J(x_f)$ gives two
nested integrals. Exchanging their order yields

\begin{equation}
  J(x_f) = \frac{1}{4}\int_2^\infty dz\, z^2\,\sigma_{\rm tot}(m_\psi^2 z^2)\,
  \mathcal{F}(z) \;+\; \frac{\sigma v|_{Z'Z'}}{x_f},
  \label{eq:J_z}
  \end{equation}
  \begin{equation}
  \mathcal{F}(z) \equiv (z^2-4)\int_{x_f}^\infty dx\, \frac{K_1(xz)}{x\,K_2(x)^2} .
  \label{eq:F_z}
\end{equation}
For fixed $x_f$, the function $\mathcal{F}(z)$ is independent of the model parameters. It is
tabulated once, and each parameter point then requires a single integral over $z$. The inner
integral diverges as $z \to 2$, while $\mathcal{F}(z)$ is finite and vanishes as
$\sqrt{z-2}$. We therefore tabulate $\mathcal{F}$ including the factor $(z^2-4)$, using the
slowly varying combination $e^{x_f(z-2)}\mathcal{F}(z)$ on a logarithmic grid in $z-2$; the
tabulated values agree with a direct evaluation of $J(x_f)$ to better than $0.01\%$. Near the
pole, the $z$-integration grid is refined according to the Breit--Wigner shape, so that the
resonance is resolved for any width. This procedure can be understood as a relativistic generalisation of the single-integral approach of Ref.~\cite{Griest:1991kn}, with a universal integral that can be tabulated once for all parameter-space points. It could readily be reused for other WIMP models featuring e.g.~scalar, pseudoscalar or vector mediators, by replacing the annihilation cross sections and estimating $x_f$.

\paragraph{Fermionic channels.}
Using the couplings defined in Sec.~\ref{sec:couplings}, the Dirac annihilation cross section
into a fermion $f$ is
\begin{align}\label{eq:sigmaf}
 \sigma_f(s)&=\frac{N_c^f}{12\pi s}\frac{\beta_f}{\beta_\psi}
 (s+2m_\psi^2)\frac{g_\psi^2}{|D(s)|^2}
 \left[(g_V^f)^2(s+2m_f^2)+(g_A^f)^2(s-4m_f^2)\right],\\
 \beta_i(s)&=\sqrt{1-4m_i^2/s},\notag
\end{align}
where $N_c^f$ is the colour multiplicity. The corresponding partial width at invariant mass
$\sqrt s$ is
\begin{equation}\label{eq:partialwidth}
 \Gamma_f(s)=\frac{N_c^f\sqrt s}{12\pi}\beta_f
 \left[(g_V^f)^2\left(1+\frac{2m_f^2}{s}\right)
 +(g_A^f)^2\left(1-\frac{4m_f^2}{s}\right)\right]\Theta(s-4m_f^2).
\end{equation}
The total width also includes the dark-fermion and bosonic channels whenever they are open.

\begin{table}[t]
\centering
\begin{tabular}{c|ccc|ccc}
 & \multicolumn{3}{c|}{$|\Delta\Omega/\Omega|$ [\%]} & \multicolumn{3}{c}{$|\Delta M_{Z'}/M_{Z'}|$ [\%]} \\
 $m_\psi$ [TeV] & median & 95\% & max & median & 95\% & max \\
\hline
 1   & 4.5 & 6.4 & 7.5 & 0.7 & 1.2 & 1.3  \\
 4   & 4.8 & 6.4 & 8.3 & 0.4 & 2.1 & 9.9  \\
 6.5 & 3.7 & 5.4 & 5.6 & 0.3 & 2.4 & 11.3 \\
 10  & 2.3 & 3.4 & 3.9 & 0.2 & 1.6 & 3.4  \\
\end{tabular}
\caption{Accuracy of the semi-analytic relic density, Eq.~\eqref{eq:omega_semi}, along the
micrOMEGAs $\Omega_\psi h^2 = 0.12$ contour. $\Delta\Omega/\Omega$ is the relative deviation
of the relic density at the contour points, and $\Delta M_{Z'}/M_{Z'}$ the displacement of
the semi-analytic contour at fixed $g_3$.}
\label{tab:semi_vs_mo}
\end{table}

\paragraph{Bosonic channels.}
Annihilation into $Zh$ and $W^+W^-$ proceeds through the Higgs current in the $Z'$
interactions of Sec.~\ref{sec:couplings}. Defining
\begin{equation}
  \mathcal{A}_H(s) = \frac{g_\psi\, g_H}{D(s)} ,
\end{equation}
the corresponding high-energy cross sections are
\begin{align}
  \sigma_{Zh}(s) &= \frac{|\mathcal{A}_H(s)|^2}{48\pi\,\beta_\psi(s)}\,(s+2m_\psi^2)\,
  \lambda^{3/2}\!\left(1, \frac{M_Z^2}{s}, \frac{m_h^2}{s}\right), \label{eq:sigmaZh}\\
  \sigma_{WW}(s) &= \frac{|\mathcal{A}_H(s)|^2}{48\pi\,\beta_\psi(s)}\,(s+2m_\psi^2)
  \left(1 - \frac{4M_W^2}{s}\right)^{3/2}, \label{eq:sigmaWW}
\end{align}
where $\lambda(a,b,c) = a^2+b^2+c^2-2ab-2ac-2bc$ and each expression vanishes below its
production threshold. These channels amount to a few-percent correction to the fermionic
rate. The total cross section entering Eq.~\eqref{eq:J_z} is $\sigma_{\rm tot} = \sum_f \sigma_f + \sigma_{Zh} + \sigma_{WW}$, while channels involving the physical link scalars are assumed to be kinematically forbidden or sufficiently suppressed to be neglected. This depends on the specific parameters of the scalar potential, but, as for the SM bosonic channels, their contribution is expected to be subleading compared to the sum over fermionic channels, with possible additional kinematic suppression.

For $m_\psi > M_{Z'}$, annihilation into $Z'Z'$ via $t$- and $u$-channel exchange of the dark
fermion opens. We include its leading non-relativistic contribution,
\begin{equation}
  \sigma v\big|_{Z'Z'} = \frac{g_\psi^4}{16\pi m_\psi^2}\,
  \frac{\big(1 - M_{Z'}^2/m_\psi^2\big)^{3/2}}{\big(1 - M_{Z'}^2/(2m_\psi^2)\big)^2}\,
  \Theta(m_\psi - M_{Z'}) ,
  \label{eq:sv_ZpZp}
\end{equation}
which is added directly to the thermal average. Including the full $s$-dependence of this
channel changes the relic density by at most $0.3\%$.

\paragraph{Propagator and width.}
Since $s \gg m_f^2$ for all SM final states in the thermally relevant region,
Eq.~\eqref{eq:partialwidth} gives $\Gamma_f(s) \simeq (\sqrt{s}/M_{Z'})\,\Gamma_f(M_{Z'}^2)$.
The running width in Eq.~\eqref{eq:propagator} then becomes
\begin{equation}
  \sqrt{s}\,\Gamma_{Z'}(s) \simeq \frac{s}{M_{Z'}}\,\Gamma_{Z'}, \qquad
  |D(s)|^2 = \big(s - M_{Z'}^2\big)^2 + \frac{s^2\,\Gamma_{Z'}^2}{M_{Z'}^2} ,
  \label{eq:prop_rw}
\end{equation}
where $\Gamma_{Z'}$ is the on-shell width. Besides the SM fermion channels of
Eq.~\eqref{eq:partialwidth}, it includes the bosonic channels,
\begin{equation}
  \Gamma_{Z'\to WW} + \Gamma_{Z'\to Zh} = \frac{g_H^2 M_{Z'}}{48\pi}
  \left[\left(1-\frac{4M_W^2}{M_{Z'}^2}\right)^{3/2}
  + \lambda^{3/2}\!\left(1,\frac{M_Z^2}{M_{Z'}^2},\frac{m_h^2}{M_{Z'}^2}\right)\right],
\end{equation}
and, for $M_{Z'} > 2m_\psi$, the dark-fermion channel,
\begin{equation}
  \Gamma_{Z'\to\psi\bar\psi} = \frac{g_\psi^2 M_{Z'}}{12\pi}\,
  \sqrt{1-\frac{4m_\psi^2}{M_{Z'}^2}}\left(1 + \frac{2m_\psi^2}{M_{Z'}^2}\right).
\end{equation}
Equation~\eqref{eq:prop_rw} is not exact for the $\psi\bar\psi$ channel, whose threshold lies
within the thermally sampled region. Since the width is dominated by SM final states, the
resulting effect on the relic density is below the percent level.

The default prescription in micrOMEGAs is instead a fixed width,
$\sqrt{s}\,\Gamma_{Z'}(s) \to M_{Z'}\Gamma_{Z'}$, which overdamps the propagator for
$s < M_{Z'}^2$ and shifts the $\Omega_\psi h^2 = 0.12$ contours, with larger effects for
broad mediators. For a consistent comparison, we have implemented Eq.~\eqref{eq:prop_rw} in
micrOMEGAs through its \texttt{improveCrossSection} routine, rescaling the $s$-channel
cross sections by the ratio of running- to fixed-width Breit--Wigner factors.

\begin{figure}
    \centering
    \includegraphics[width=0.495\linewidth]{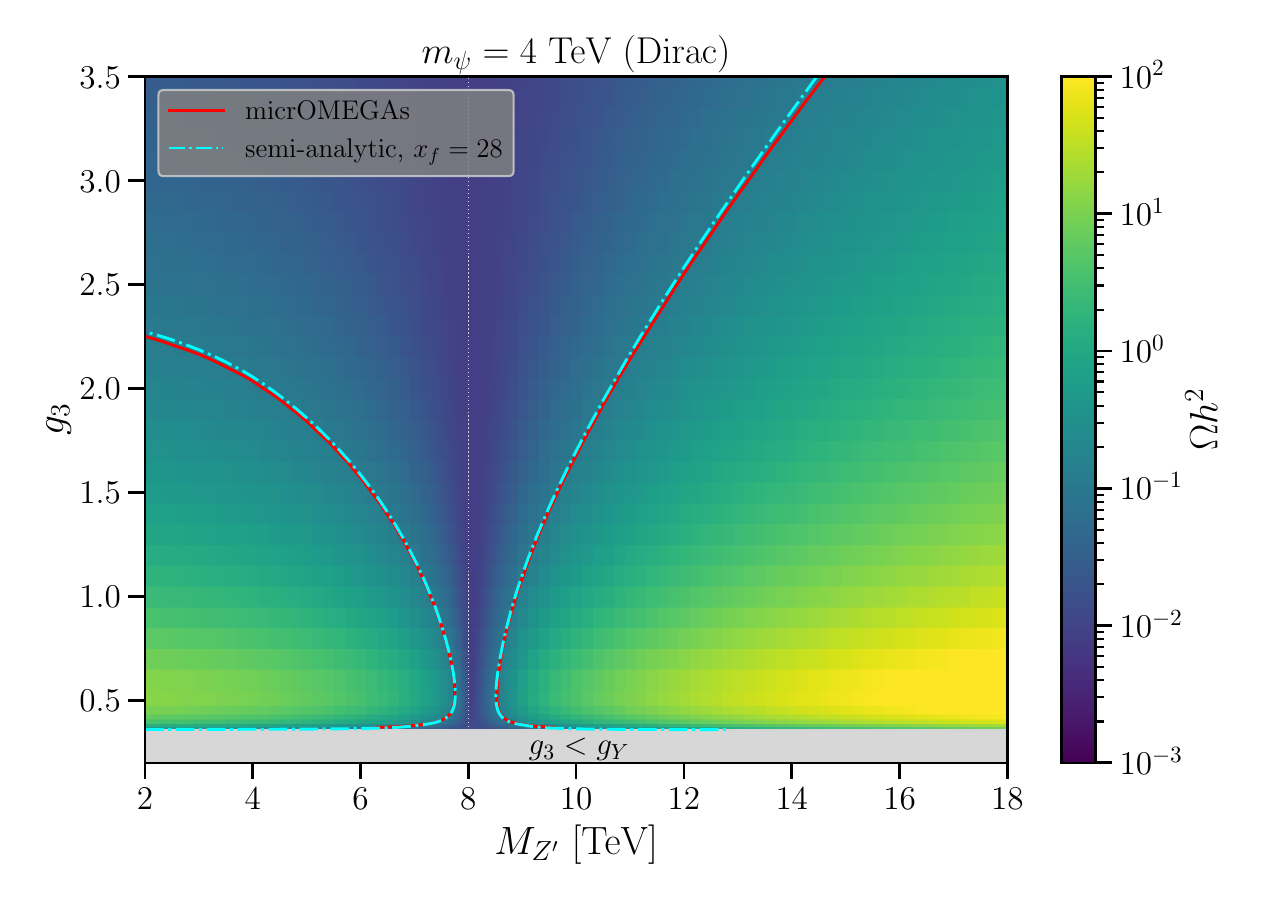}
    \includegraphics[width=0.495\linewidth]{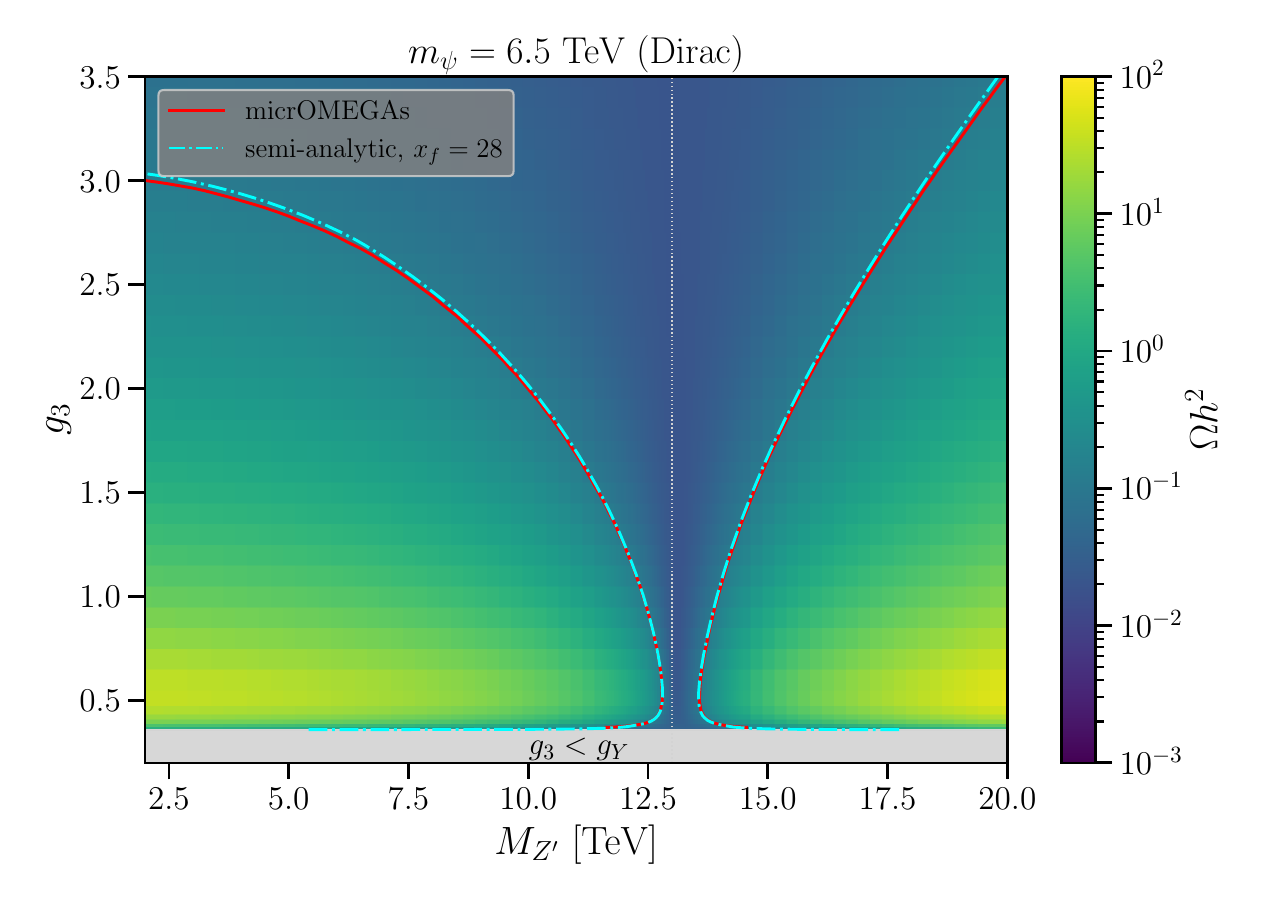}
\caption{Contours of $\Omega_\psi h^2 = 0.12$ in the $(M_{Z'}, g_3)$ plane for a Dirac dark matter
candidate with $m_\psi = 4$ and $6.5$ TeV. The colour map shows the relic density
computed with micrOMEGAs, and the red solid line is the corresponding $\Omega_\psi h^2 = 0.12$
contour. The cyan dash-dotted line is the semi-analytic result of Eq.~\eqref{eq:omega_semi}, evaluated
at $x_f = 28$. Both calculations use the running-width propagator of Eq.~\eqref{eq:prop_rw}. The vertical dotted line indicates $M_{Z'} = 2m_\psi$, and the grey band is the region $g_3 < g_Y$.}
\label{fig:semi_vs_mo}
\end{figure}

\paragraph{Comparison with micrOMEGAs.}

We validate Eq.~\eqref{eq:omega_semi} against the numerical solution of the Boltzmann equation
obtained with micrOMEGAs~7.1.4 \cite{Belanger:2026asz}, in which we implemented the model with the couplings of Sec.~\ref{sec:couplings}, the same annihilation channels, and the running-width propagator of Eq.~\eqref{eq:prop_rw}, as described above. Like our treatment, micrOMEGAs assumes
kinetic equilibrium. Unlike it, micrOMEGAs solves for $Y(x)$ numerically, retains inverse
annihilations and the abundance at freeze-out, includes the temperature dependence of $g_*$ and
$g_{*s}$, and determines the freeze-out point for each parameter point rather than fixing $x_f$.
To illustrate the accuracy of the semi-analytical approximation, we evaluate both methods on grids in the $(M_{Z'},g_3)$ plane for $m_\psi=1, 4, 6.5$ and $10$~TeV. We quantify
the agreement in two ways. The first is the relative deviation $\Delta\Omega/\Omega$ of the
semi-analytic relic density, evaluated at the points of the micrOMEGAs $\Omega_\psi h^2=0.12$
contour. The second is the displacement $\Delta M_{Z'}/M_{Z'}$ of the semi-analytic contour at
fixed $g_3$. The results are
summarised in Fig.~\ref{fig:semi_vs_mo} (for $m_\psi = 4$ and $6.5$ TeV) and Tab.~\ref{tab:semi_vs_mo}.

Along the contour, the semi-analytic relic density agrees with micrOMEGAs within $8.3\%$, with
median deviations of $2$--$5\%$. The largest deviations occur for narrow resonances just above
$M_{Z'}=2m_\psi$, where $\langle\sigma v\rangle(x)$ varies most rapidly around freeze-out. There,
however, $\Omega_\psi h^2$ depends steeply on $M_{Z'}$, so the contours move by less than $1\%$
over most of the parameter space and by less than $2.5\%$ for $95\%$ of the points. The largest
displacements, up to about $11\%$, appear on the branch $M_{Z'}<2m_\psi$ at large $g_3$, where the
mediator is broad, $\Gamma_{Z'}/M_{Z'}\gtrsim0.2$, and $\Omega_\psi h^2$ depends only weakly on
$M_{Z'}$.

The residual differences come mainly from neglecting $1/Y(x_f)$, which raises the relic density
at the few-percent level, from the variation of the actual freeze-out point around $x_f=28$, and
from the constant $g_*$. The agreement remains at the same level for $m_\psi=1$~TeV, below the
range in which $x_f=28$ is representative. 

Since both calculations share the propagator of Eq.~\eqref{eq:prop_rw}, the comparison does
not test the approximate treatment of the $\psi\bar\psi$ contribution to the running width.
Including its exact threshold dependence changes the relic density by less than one percent,
consistent with ${\rm BR}(Z'\to\psi\bar\psi)\le5.4\%$ throughout the parameter space
(Sec.~\ref{sec:collider}).

With about $1$~ms per parameter point, after a one-time tabulation of $\mathcal{F}(z)$,
compared with $0.2$--$0.6$~s for micrOMEGAs, the semi-analytic method is well suited to the
scans of Sec.~\ref{sec:results}.

\section{Nuclear recoil formulae and the inelastic regime} \label{app:inelastic}
\setcounter{equation}{0}
In this appendix we collect the numerical inputs and the expressions used to obtain the direct-detection bounds in Section~\ref{sec:dd}. In particular, we describe the isotope-dependent recoil spectrum, its integration over the velocity distribution, and the normalisation to the experimental bounds.

\paragraph{Effective couplings.}
In addition to the two tree-level contributions in Eq.~\eqref{eq:cq_Z}, we include the leading logarithmic contributions from the third-family fermions, following Ref.~\cite{Demetriou:2025ewa},
\begin{align}
 C_q^{\rm loop}={}&-\sum_{f=t,b,\tau}N_c^f
 \left[\frac{g_L^2 g_{A,Z}^f g_{V,Z}^q m_f^2}
 {4\pi^2\cos^2\theta_W M_Z^2}
 (C_{VL}^{\psi f}-C_{VR}^{\psi f})+\frac{e^2 Q_f Q_q}{24\pi^2}
 (C_{VL}^{\psi f}+C_{VR}^{\psi f})\right]
 \log\frac{M_{Z'}^2}{m_f^2},\label{eq:DD_loop_app}\\
 C_{VL,VR}^{\psi f}={}&-\frac{g_3^2Y_{f_{L,R}}}{4M_{Z'}^2},
 \qquad g_{A,Z}^f=\frac{T_3^f}{2},\qquad
 g_{V,Z}^q=\frac{T_3^q}{2}-Q_q\sin^2\theta_W.\notag
\end{align}
Here $N_c^f$ is the colour multiplicity, $e^2=4\pi\alpha_{\rm em}$ and $g_L=e/\sin\theta_W$. The matching scale is taken to be $M_{Z'}$. The proton and neutron coefficients are obtained by adding the tree and loop contributions at the amplitude level, as in Eqs.~\eqref{eq:ddoperator} and \eqref{eq:cq}. At very large $g_3$ values, this contribution can provide meaningful corrections to the leading $Z$-induced contribution.

\paragraph{Nuclear recoil spectrum.}
Starting from the event rate per individual nuclear species \eqref{eq: Rateevent}, for natural xenon ($Z=54$), the event rate per unit detector mass is the sum of the rates of the individual isotopes, weighted by their mass fractions,
\begin{equation}
 \frac{dR}{dE_R}=\sum_i w_i\frac{dR_{A_i}}{dE_R},\qquad
 w_i=\frac{\eta_i m_{A_i}}{\sum_j\eta_j m_{A_j}}\,.
 \label{eq:DD_isotope_rate}
\end{equation}
Here, $\eta_i$ denotes the number abundance of isotope $i$. Inserting the coherent cross section of Eq.~\eqref{eq:sigma_delta} into Eq.~\eqref{eq: Rateevent}, one obtains
\begin{equation}
 \frac{dR_{A_i}}{dE_R}=\frac{\rho_\psi}{4\pi v_0m_\psi}
 \left[ZC_p+(A_i-Z)C_n\right]^2 F_{A_i}^2(q_i)
 \mathcal T(x_i,y,z),
 \label{eq:DD_rate_app}
\end{equation}
where the nuclear mass in the cross section cancels against
the inverse nuclear mass in Eq.~\eqref{eq: Rateevent}, and
$\mathcal{T}(x_i,y,z)$ is the dimensionless velocity
integral defined below, with
\begin{equation}
 x_i=\frac{v_{\min,i}(E_R)}{v_0},\qquad
 y=\frac{v_E}{v_0},\qquad z=\frac{v_{\rm esc}}{v_0},\qquad
 \mu_{A_i}=\frac{m_\psi m_{A_i}}{m_\psi+m_{A_i}}\,.
\end{equation}
The minimum velocity $v_{\min,i}$ follows from Eq.~\eqref{eq:vmin} with the corresponding nuclear mass and reduced mass. The velocity integral is evaluated analytically for the truncated Maxwell--Boltzmann distribution,
\begin{equation}
 f_{\rm lab}(\mathbf v)=\frac{\exp[-|\mathbf v+\mathbf v_E|^2/v_0^2]}
 {N_{\rm esc}\pi^{3/2}v_0^3}
 \Theta(v_{\rm esc}-|\mathbf v+\mathbf v_E|),\qquad
 N_{\rm esc}=\operatorname{erf}(z)-\frac{2z}{\sqrt\pi}e^{-z^2}.
\end{equation}
For $y<z$, as is the case for the halo parameters adopted here, this gives
{\footnotesize\begin{align}
 \mathcal T(x,y,z)&=2v_0\int_{v\geq xv_0}d^3v\,\frac{f_{\rm lab}(\mathbf v)}{v}=\frac{1}{N_{\rm esc}y}\begin{cases}
 \operatorname{erf}(x+y)-\operatorname{erf}(x-y)
 -\dfrac{4y}{\sqrt\pi}e^{-z^2},&0\leq x<z-y,\\[5pt]
 \operatorname{erf}(z)-\operatorname{erf}(x-y)
 -\dfrac{2(z+y-x)}{\sqrt\pi}e^{-z^2},&z-y\leq x<z+y,\\[5pt]
 0,&x\geq z+y.
 \end{cases}\label{eq:DD_velocity_integral}
\end{align}
}
\noindent 
Here, $\operatorname{erf}(x)$ denotes the error function. We use $\rho_\psi=0.3\,\mathrm{GeV/cm^3}$, $v_0=220\,\mathrm{km/s}$, $v_E=232\,\mathrm{km/s}$ and $v_{\rm esc}=544\,\mathrm{km/s}$, neglecting the annual modulation of $v_E$. The numerical isotope inputs are
\begin{equation}
 \begin{array}{c|rrrrrrr}
 A_i&128&129&130&131&132&134&136\\ \hline
 100\,\xi_i&1.92&26.44&4.08&21.18&26.89&10.44&8.87
 \end{array},\qquad \eta_i=\frac{\xi_i}{\sum_j\xi_j}.
 \label{eq:DD_xenon_inputs}
\end{equation}
The two rare isotopes $^{124}$Xe and $^{126}$Xe are neglected, and the remaining abundances are normalised to unity. We set $m_{A_i}=A_i m_u$, with $m_u=0.931494\GeV$, and use $m_N=0.939\GeV$ for the nucleon mass. For the Helm form factor in Section~\ref{sec:dd} we take
\begin{equation}
 R_{1,i}=\sqrt{r_i^2-5s_H^2},\qquad
 r_i=1.2\,A_i^{1/3}\,\mathrm{fm},\qquad s_H=1\,\mathrm{fm}\,.
\end{equation}

\paragraph{Experimental limits.}
To obtain the inelastic bounds, we use an integrated-rate recast of the LZ results. Defining
\begin{equation}
 I_i(m_\psi,\delta)=\int_{E_{\min}}^{E_{\max}}dE_R\,
 \epsilon(E_R) F_{A_i}^2(q_i)\mathcal T(x_i,y,z),
 \qquad R=\int_{E_{\min}}^{E_{\max}}dE_R\,\epsilon(E_R)\frac{dR}{dE_R},
 \label{eq:DD_recoil_integral}
\end{equation}
where $\epsilon(E_R)$ denotes the acceptance, the expected number of events is $\mathcal E R$ for an exposure $\mathcal E$. The overall normalisation can be calibrated to a published limit and hence cancels in the ratio of rates. In the sharp-window approximation, the acceptance is taken to be unity inside the integration interval and zero outside it.
For the numerical reconstruction of the bounds in Fig.~\ref{fig:constraints} and \ref{fig:global} we integrate between 1 and 270 keV with unit acceptance.
The dependence on the precise choice of the recoil window and the Helm parametrisation is largely cancelled by normalising to the experimental rate at the same splitting.

The upper panel of Fig.~6 of Ref.~\cite{LZ:2026axp} provides 90\% CL intervals on the dimensionless coefficient $(c_1^s m_v^2)^2$ of the isoscalar $\mathcal O_1$ interaction, for $m_{\rm ref}=1\TeV$ and different values of $\delta$, with $m_v=246.22\GeV$. In our convention the isoscalar reference interaction corresponds to $C_p=C_n=c_1^s$. Its nucleon cross section at $m_{\rm ref}$ is $\sigma_n^{\rm ref}=\mu_n^2(m_{\rm ref})(c_1^s m_v^2)^2/(\pi m_v^4)$. A reference limit at splitting $\delta_{\rm ref}$ can be mapped onto our parameter space by requiring
\begin{equation}
 \frac{R}{R_{\rm lim}^{\rm ref}}=
 \frac{m_{\rm ref}}{m_\psi}\frac{m_v^4}{[(c_1^s m_v^2)^2]_{\rm lim}}
 \frac{\sum_i w_i[ZC_p+(A_i-Z)C_n]^2 I_i(m_\psi,\delta)}
 {\sum_i w_i A_i^2 I_i(m_{\rm ref},\delta_{\rm ref})}\leq 1.
 \label{eq:DD_rate_recast}
\end{equation}
For the exclusion limits in Figs.~\ref{fig:constraints} and \ref{fig:global}, we choose $\delta_{\rm ref}=\delta$ and use the upper $90\%$ CL limits from the LZ26 HEPdata\footnote{\url{https://www.hepdata.net/record/ins3199115?version=1}} release at $m_{\rm ref}=1\TeV$:
\begin{equation}
 \begin{array}{c|rrrr}
 \delta\ [\mathrm{keV}]&0&50&100&200\\\hline
 c_1^s m_v^2&4.20\times10^{-5}&8.60\times10^{-5}&2.68775\times10^{-4}&2.30\times10^{-3}\\
 \sigma_{n,\rm lim}^{s}\ [\mathrm{cm}^2]&5.235\times10^{-47}&2.195\times10^{-46}&2.144\times10^{-45}&1.570\times10^{-43}
 \end{array}.
 \label{eq:DD_LZ_inputs}
\end{equation}
The exposure and the overall normalisation of the local density cancel from the ratio in Eq.~\eqref{eq:DD_rate_recast}. The splitting dependence of the experimental limits is thus retained, while the isotope-dependent response accounts for the change in DM mass and the isospin-violating couplings of our model.

The LZ limits for different mass splittings are reported at a reference DM mass $m_{\rm ref}=1\TeV$. We extrapolate these limits to higher DM masses by requiring the same integrated recoil rate, which gives
\begin{equation}
\frac{[c_{1,\rm lim}^s(m_\psi,\delta)]^2}
{[c_{1,\rm lim}^s(m_{\rm ref},\delta)]^2}
=
\frac{m_\psi}{m_{\rm ref}}
\frac{\sum_i w_i A_i^2 I_i(m_{\rm ref},\delta)}
{\sum_i w_i A_i^2 I_i(m_\psi,\delta)}\,.
\end{equation}
For $m_\psi\gg m_{A_i}$, the recoil spectrum becomes approximately independent of the DM mass, and the limits on both the squared Wilson coefficients and the nucleon cross sections scale linearly with $m_\psi$, as expected from the DM flux. We have validated this extrapolation against the HEPdata results at $m_\psi=4\TeV$, finding agreement within $15\%$ in the squared Wilson coefficients for $\delta\leq200\,\mathrm{keV}$, corresponding to shifts in the mediator mass bounds of less than $4\%$. We adopt this prescription both for the exclusion limits and for the two-sided confidence interval associated with the high-recoil LZ event. For the interpretation of the latter in Fig.~\ref{fig:lzevent}, we use the two-sided $90\%$ CL interval reported by LZ at $m_{\rm ref}=1\TeV$ and $\delta=150\,\mathrm{keV}$,
\begin{equation}
4.823\times10^{-8}\lesssim(c_1^s m_v^2)^2\lesssim7.056\times10^{-7}\,.
\end{equation}
The two limits of this interval are extrapolated to higher DM masses following the same prescription as for the exclusion limits, and mapped onto our parameter space using Eq.~\eqref{eq:DD_rate_recast}.

\paragraph{Future direct-detection sensitivities.}
For the XLZD projection in Fig.~\ref{fig:global} we use the projected 90\% CL spin-independent exclusion for an exposure of $1000\,\mathrm{t\,yr}$ from Fig.~2 (left panel) of Ref.~\cite{XLZD:2024nsu}, extending the curve linearly with $m_\psi$ beyond $10\TeV$. For comparison, the idealised xenon sensitivity assumes the same exposure, negligible backgrounds and unit acceptance between 1 and 270 keV. The 90\% CL Poisson upper limit for zero observed events is $N_{90}=-\log(0.1)=2.303$. We obtain the corresponding isoscalar cross-section sensitivity by requiring $\mathcal E R=N_{90}$ in the elastic limit. This yields approximately $8.0\times10^{-49}\,\mathrm{cm}^2$ at $m_\psi=10\TeV$.

\bibliographystyle{JHEP}
\bibliography{article_refs}
\end{document}